\documentclass[11pt, dvipsnames]{article}

\usepackage[preprint]{acl}

\usepackage{times}
\usepackage{latexsym}
\usepackage[T1]{fontenc}
\usepackage[utf8]{inputenc}
\usepackage{microtype}
\usepackage{inconsolata}
\usepackage{amsmath}
\usepackage{amssymb}
\usepackage{graphicx}
\usepackage{subfig}
\usepackage{adjustbox}
\usepackage{algorithm}
\usepackage{algpseudocode}
\usepackage{dblfloatfix}
\usepackage{multirow}
\usepackage{booktabs}
\usepackage{verbatim}
\usepackage{balance}
\usepackage{array}
\usepackage{float}
\usepackage{afterpage}
\usepackage{wrapfig}
\usepackage[table]{xcolor}

\AtBeginDocument{%
  }

\newcommand{\up}[1]{\cellcolor{green!18}\textbf{#1}}
\newcommand{\dn}[1]{\cellcolor{red!15}\textbf{#1}}

\title{What Does Personalization Buy a Small RAG Writer?\\Topic, Length and Judges in Personalized Long-Form Generation}

\author{
  Ghadir Alselwi\textsuperscript{1},
  Basem Suleiman\textsuperscript{1},
  Hakim Hacid\textsuperscript{2},
  Flora D. Salim\textsuperscript{1},
  Imran Razzak\textsuperscript{3,1} \\
  \textsuperscript{1}University of New South Wales, Sydney, NSW, Australia \\
  \textsuperscript{2}Technology Innovation Institute, Abu Dhabi, UAE \\
  \textsuperscript{3}Mohamed Bin Zayed University of Artificial Intelligence, Abu Dhabi, UAE \\
  \texttt{\{g.alselwi,b.suleiman,flora.salim\}@unsw.edu.au, imran.razzak@mbzuai.ac.ae}
}

\begin{document}
\maketitle

\begin{abstract}
Personalized generation often places a user's retrieved past writing in the prompt.
We study what this context contributes to small open language models and whether agentic inference or training improves user-specific generation.
Across LongLaMP and LaMP, we compare target-user profiles, topic-matched other-user profiles and no-profile conditions, and we evaluate LLM judges and authorship models on real texts.
First, critique-and-refine, evidence planning and draft selection do not reliably beat a retrieval draft.
Second, on long-form LongLaMP a topic-matched other user's profile appears to retain 56--98\% of the target user's METEOR gain at 7B, but this share is largely a length effect: no-profile drafts are much shorter, and once drafts are length-matched, or scored with BERTScore or authorship models, most of the gain comes from the target user's own texts, as on short-form LaMP-4/5/7.
Third, LLM judges up to 72B track query relevance more than style; contrastive LUAR identifies the target user's real text with 84--98\% accuracy, above every judge on reviews and topic writing.
Finally, training small (1.5B--7B) writers does not improve user style: apparent gains reflect output length or profile copying.
We will release the protocol, code and authorship pairs.
\end{abstract}

\section{Introduction}

Personalized text generation asks a model to write as a particular user would: an abstract in a researcher's style, a review in a customer's voice, a forum post with a user's habits of phrasing \citep{salemi2024lamp,kumar2024longlamp}.
The standard approach is retrieval-augmented generation (RAG), which retrieves a few of the user's past texts and adds them to the prompt \citep{salemi2024lamp,salemi2024optimization}.
Recent work goes further, with critics that give profile-grounded feedback \citep{maram2026iterative,ueda2025prefine}, agents with memory tools \citep{zhang2026personaagent}, reasoning over the profile \citep{salemi2025reasoning,ni2026sparse}, verifiers that pick among candidates \citep{zhang2026test,wu2026prefreward}, and training objectives that contrast a user's context with other or missing context \citep{bu2025personalized,ma2026personalizing,zhang2025prlm,nam2026maximizing}.

We ask a basic question that precedes these design choices: \emph{what does retrieved user history contribute to a small writer, and how much of that contribution is user-specific?}
We study instruction-tuned models with 0.5B--14B parameters that run on one commodity GPU (plus a 72B writer for the decomposition), using controlled experiments on LongLaMP and LaMP with fixed samples, paired bootstrap confidence intervals, and both judge-based and judge-free metrics.
Closest to this question, ENOUGH \citep{liu2026less} found on LaMP that content-matched records of other users give almost the full gain. We extend this to long-form generation, per task, with the whole profile swapped for a topic-matched user's, a no-profile point and writers of several sizes, and we show that on long-form text the apparent topical share depends on the metric: it is large under raw METEOR but shrinks sharply once length is controlled.

The experiments address four research questions, each asking where the user signal is: in what agentic inference adds, in what the profile adds, in what evaluators can see, and in what training can add.
\textbf{RQ1} asks whether agentic inference improves on retrieval. The tested methods add little, while larger writers gain much more from the retrieved profile (\S\ref{sec:agentic}), which raises the question of RQ2: is that gain about the user?
\textbf{RQ2} asks whether profile gains reflect the target user or topical information. On LongLaMP, topic-matched other-user profiles retain 56--98\% of the raw METEOR gain from target-user profiles for 7B Qwen2.5 and Falcon3 writers, but no-profile drafts are up to five times shorter; with length-matched METEOR, BERTScore or authorship scores the topical part is small or absent and the target user's profile wins, as on LaMP-4/5/7. Drafts also vary less across users than the users themselves and stay close to the model's default style (\S\ref{sec:decomp}).
\textbf{RQ3} asks whether evaluators can see this user signal. LLM judges rely on query relevance more than on style; contrastive LUAR distinguishes target-user texts from topic-matched alternatives more reliably, but style-matched alternatives chosen by another style model are harder (\S\ref{sec:judges}).
\textbf{RQ4} asks whether training can enlarge it. Across offline DPO and five GRPO designs, apparent gains come from output length or profile copying, and an authorship reward with copy filtering does not beat a METEOR reward (\S\ref{sec:training}).

Together, these results show that current evaluation and training largely miss the user signal: overlap metrics credit length and topic for gains that are largely user-specific, LLM judges barely see style, and training small writers does not add it.
This paper makes three contributions: (1) an own-profile, other-user-profile and no-profile decomposition, with length-matched, embedding-based and authorship metrics, across long- and short-form tasks and eleven writers from three model families (ten on LaMP), with a measure of how much drafts vary across users; (2) an evaluation of LLM judges and authorship models on real target-user texts against topic-matched and style-matched alternatives; and (3) a diagnostic analysis of test-time methods and training objectives for user-specific generation. We will release the code, prompts, generated drafts, scores and authorship pairs.

\section{Related Work}
\label{sec:related}

\paragraph{Benchmarks and evaluation.}
LaMP \citep{salemi2024lamp} introduced retrieval-augmented personalization over short outputs, and LongLaMP \citep{kumar2024longlamp} extends it to long-form abstracts, product reviews, topic writing and email.
Long-form outputs are often scored with LLM judges following ExPerT \citep{salemi2025expert} and G-Eval \citep{liu2023g}, alongside overlap metrics \citep{banerjee2005meteor,lin2004rouge} and BERTScore \citep{zhang2019bertscore}.
Evaluating style is hard: single metrics and evaluators are unreliable \citep{jangra2026evaluating}, LLMs imitate informal styles poorly \citep{wang2025catch}, personalized outputs fall short of the target author \citep{sawant2026theory}, and LLMs identify authors above chance \citep{wen2024aidbench}. LLM-assisted writing also narrows linguistic diversity \citep{sourati2026shrinking,thejaswi2026linguistic}, and persona simulations compress graded differences between people \citep{weatherhead2026imperfectly}; we test this for profile-conditioned drafts. We test how well judges recognize a user and compare them with authorship representations, namely LUAR \citep{rivera2021learning} and content-independent style embeddings \citep{wegmann2022same}.

\paragraph{Agentic personalization.}
PerFine \citep{maram2026iterative} adapts Self-Refine \citep{madaan2023self} with a profile-grounded critic and a Knockout step, and PREFINE \citep{ueda2025prefine} uses simulated-user critics.
PersonaAgent \citep{zhang2026personaagent} adds memory tools and test-time persona alignment, PAT \citep{ni2026sparse} separates style and topic evidence, and PR2 \citep{amirizaniani2026learning} learns multi-step personal retrieval with reinforcement learning.
\citet{zhang2026test} show that best-of-$N$ selection needs a trained per-user reward model, PrefReward \citep{wu2026prefreward} reranks reviews by a style-preference matrix, and \citet{pandey2026can} find that small models are limited by how they use retrieved context.

\paragraph{Is the gain about the user?}
Closest to our decomposition is ENOUGH \citep{liu2026less}, which selects a minimal profile for a frozen 9B generator on six LaMP tasks; swapping single records for content-matched records of other users lowers its quality index only from 100 to 99.1.
We instead swap the whole retrieved profile, include a no-profile point, and report per task on LongLaMP and LaMP-4/5/7 across up to eleven writers (\S\ref{sec:decomp}).

\paragraph{Contrasting a user's context with other or no context.}
At decoding time, Context Steering \citep{pandey2024cos} and CoSteer \citep{lv2026costeer} amplify the difference between predictions with and without the user's context, and CoPe \citep{bu2025personalized} contrasts a per-user adapter with the base model.
For training, SSFO \citep{tang2025ssfo} and Context-DPO \citep{bi2025context} contrast answers with and without context, MIPO \citep{nam2026maximizing} prefers responses written with the correct context over no or a random context, \citet{takayama2025persona} use persona-swapped responses as DPO negatives, C-BPO \citep{ma2026personalizing} uses other users' real texts as implicit negatives, PrLM \citep{zhang2025prlm} rewards the contrast between profile and no-profile outputs, REST-PG \citep{salemi2025reasoning} self-trains reasoning over the profile, and BUMP \citep{ju2026self} uses other users as negatives to train a profile generator.
Our training experiments (\S\ref{sec:training}) test variants of these ideas with topic-matched other users, length control and an authorship reward.

\paragraph{Style rewards and reward hacking.}
Authorship models have served as rewards for style transfer \citep{liu2024authorship} and for stories in the style of classic authors \citep{liu2026capturing}.
Optimizing a proxy reward overfits it \citep{gao2023scaling}; Authored-Sentence Credit \citep{pham2026copying} gives no reward to sentences copied from retrieved context in GRPO for long-form RAG, which motivates our copy guard.

\section{Task, Protocol and Decomposition}
\label{sec:protocol}

\paragraph{Task.}
Each example gives a query $x$ (e.g.\ a paper title or a product description and rating), a profile $P$ of the user's past texts, and the user's real text $y^\ast$.
A system writes $\hat{y}$ from $x$ and $P$ and never sees $y^\ast$.
The \emph{retrieval draft} $y_0$ uses the $k{=}4$ profile entries that best match $x$ under BM25 \citep{robertson2009probabilistic}.

\begin{figure}[t]
\centering
\includegraphics[width=0.95\columnwidth]{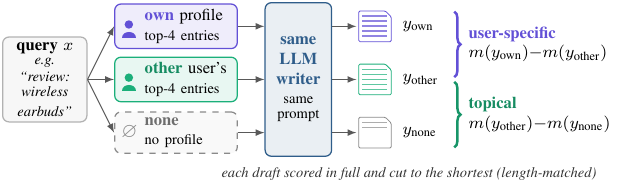}
\caption{Own / other / none decomposition. The same writer and prompt produce three drafts for each query, and metric differences between them give the topical and user-specific parts of the profile gain.}
\label{fig:protocol}
\end{figure}

\paragraph{Own / other / none decomposition.}
For each query we write three drafts with an otherwise identical prompt (Figure~\ref{fig:protocol}): with the user's own top-4 entries ($y_\text{own}$), with the top-4 entries of another user for the same query ($y_\text{other}$), and with no profile ($y_\text{none}$).
For a metric $m$,
\begin{align*}
\underbrace{m(y_\text{own}) - m(y_\text{none})}_{\text{total}}
  &= \underbrace{m(y_\text{other}) - m(y_\text{none})}_{\text{topical}} \\
  &\quad + \underbrace{m(y_\text{own}) - m(y_\text{other})}_{\text{user-specific}} .
\end{align*}
``Topical'' is operational: the gain another user's on-topic profile gives under this swap and metric, which may include shared domain style.
On LongLaMP the other user is the validation example with the most similar query under BM25 that shares no profile entry with the user.
On LaMP we use two other users: a random one, and a \emph{topic-matched} one whose top-$k$ entries have the highest mean BM25 score for the query among all users of the split.

\paragraph{Statistics.}
Each experiment answers one question, and we report its outcome whether positive or negative.
LongLaMP experiments use 200 validation samples per task (seed 42) and LaMP experiments 500 dev samples per task, reused throughout, so all comparisons are paired.
We report the mean paired difference with a 95\% confidence interval (CI) from a paired bootstrap over samples (2,000 resamples; \citealp{koehn2004statistical}; see \citealp{dror2018hitchhiker}); in tables, green and red cells mark a CI above or below zero, which we call significant.

\paragraph{Confounds.}
Choices among drafts are compared with the same number of drafts from one prompt, to control for chance.
METEOR rewards recall, so longer drafts score higher; \emph{length-matched METEOR} therefore cuts all compared drafts of a sample to the shortest one before scoring.
Selection is scored by a second judge and by METEOR, to control for judge self-agreement.
For trained writers we also measure \emph{copying}: in the LaMP-4 counterfactual runs, the share of a draft's word 3-grams that appear in the profile entries it was shown; with the style reward, which removes copied sentences before scoring, the share of sentences whose 3-grams mostly come from those entries.

\section{Experimental Setup}
\label{sec:setup}

\paragraph{Data.}
We use the LongLaMP user split, with validation sets of abstract generation (4,562 examples), product reviews (1,826) and topic writing (2,453), whose real texts average 144, 305 and 274 words, and the user-based dev split of LaMP-4 (news headlines), LaMP-5 (paper titles) and LaMP-7 (tweet paraphrasing).
Training experiments use disjoint training users.

\paragraph{Models.}
Writers are Falcon3 \citep{falcon3} at 1B, 3B and 7B and Qwen2.5 \citep{qwen2025qwen25technicalreport} at 0.5B, 1.5B, 3B and 7B, all instruction-tuned; Falcon3-3B writes in the agentic experiments and Qwen2.5-1.5B is the writer we train.
The decomposition adds Llama-3.2-3B, Llama-3.1-8B \citep{grattafiori2024llama}, Qwen2.5-14B and Qwen2.5-72B (both 4-bit AWQ, \citealp{lin2024awq}).
The critic is Qwen2.5-7B-Instruct, and the judges are Llama-3.1-8B-Instruct \citep{grattafiori2024llama} and Granite-3.3-8B-Instruct \citep{granite2025}, with Qwen2.5-7B-Instruct and Qwen2.5-72B-Instruct (AWQ) added in the judge check.
All models are served with vLLM \citep{kwon2023efficient}, mostly on single NVIDIA L4 GPUs (the 72B models and the 7B training runs on one H100 NVL or RTX PRO 6000 GPU); writing temperature is 0.6 (Appendices~\ref{app:models} and~\ref{app:impl}).

\paragraph{Metrics.}
METEOR and ROUGE-L (both $\times 100$) and BERTScore (rescaled F1 $\times 100$, RoBERTa-large; reported only) compare a draft with $y^\ast$.
The judge \emph{reference score} rates a draft against $y^\ast$ with PerFine's ExPerT-derived prompt, and the \emph{profile score} rates how likely the user wrote the draft given their past texts and the query; following G-Eval, a score is the probability-weighted mean of the digits 0--4 from the judge's first-token log-probabilities, shown on a 0--1 scale.
The \emph{user-discriminative style score} is $U(y) = \cos(y, u) - \tfrac{1}{5}\sum_{j=1}^{5}\cos(y, o_j)$, where $u$ is the LUAR author vector of the user's texts and $o_j$ are author vectors of five topic-matched other users' texts for the same query.

\section{RQ1: Do Agentic Steps Help a Small Writer?}
\label{sec:agentic}

No agentic method reliably beat the retrieval draft (Table~\ref{tab:agentic} in Appendix~\ref{app:agentic}), while profile use clearly grows with writer size.

\paragraph{Critique-and-refine reduces quality.}
We reimplement PerFine \citep{maram2026iterative} with three rounds and Knockout.
METEOR falls by 1.85 and 1.70 points on abstracts and reviews and the Llama reference score by 0.019, and the losses are larger on drafts whose length did not change, so they are not a length effect.
Revisions shorten and thin the text, Knockout keeps the old draft in 51--70\% of rounds, and content advice often comes from the wrong evidence (Appendix~\ref{app:agentic}).

\paragraph{Evidence selection is ineffective; draft selection yields limited gains.}
Six evidence strategies (none, BM25, style-typical, mixed, random, BM25 plus target length) give drafts that are no better than resampling one prompt.
Picking among drafts with the profile score raises METEOR on every task, but crossing the two judges confirms the gain on only one task per direction, and the selectors capture about a third of the oracle's gain, in line with \citet{zhang2026test}.

\paragraph{Evidence use grows with size, but agentic steps still add little.}
With Qwen2.5-7B as writer the profile is worth 9--16 METEOR points, five to ten times the 3B writer's dependence, yet refinement, evidence choice and diverse pools still add at most about one point.
Across seven writers (Figure~\ref{fig:size} in Appendix~\ref{app:agentic}), the largest writer in each family gains more from the profile than the smallest on every task (by 7.7 to 11.5 METEOR for Qwen2.5 and 5.6 to 17.2 for Falcon3), while Falcon3-1B is \emph{harmed} by the profile ($-6.7$ METEOR on reviews, $-5.7$ on topic writing).
\emph{Takeaway:} retrieval is a strong baseline for small writers, but a METEOR gain alone cannot establish whether a model has learned the user's writing or benefited from topical information and longer output.

\section{RQ2: Topic or User? Decomposing the Profile Gain}
\label{sec:decomp}

\begin{table}[t]
\centering
\small
\setlength{\tabcolsep}{3.5pt}
\begin{adjustbox}{max width=\linewidth}
\begin{tabular}{@{}lcccccc@{}}
\toprule
& \multicolumn{2}{c}{Abstracts} & \multicolumn{2}{c}{Reviews} & \multicolumn{2}{c}{Topic} \\
\cmidrule(lr){2-3}\cmidrule(lr){4-5}\cmidrule(lr){6-7}
Writer & Top. & Spec. & Top. & Spec. & Top. & Spec. \\
\midrule
Qwen2.5-7B & \up{+6.11} & \up{+3.59} & \up{+8.97} & \up{+1.74} & \up{+13.91} & \up{+2.52} \\
Falcon3-7B & \up{+2.62} & \up{+2.08} & \up{+9.13} & +0.23 & \up{+9.88} & \up{+2.03} \\
Falcon3-3B & \dn{$-$1.25} & \up{+2.41} & \up{+1.90} & +0.25 & \up{+6.52} & \up{+1.22} \\
Qwen2.5-1.5B & \up{+1.89} & \up{+2.66} & \up{+7.88} & \up{+1.52} & \up{+3.42} & $-$0.49 \\
Falcon3-1B & \dn{$-$0.93} & \up{+1.49} & \dn{$-$7.35} & +0.22 & \dn{$-$7.33} & +1.13 \\
\midrule
\multicolumn{7}{@{}l}{\emph{7B, length-matched METEOR}} \\
Qwen2.5-7B & +0.06 & \up{+1.40} & \dn{$-$0.24} & \up{+0.46} & +0.16 & \up{+1.34} \\
Falcon3-7B & $-$0.44 & \up{+1.62} & \dn{$-$0.29} & \up{+0.22} & \up{+0.34} & \up{+0.60} \\
\bottomrule
\end{tabular}
\end{adjustbox}
\caption{LongLaMP decomposition, METEOR. Top.\ = topical part ($y_\text{other} - y_\text{none}$), Spec.\ = user-specific part ($y_\text{own} - y_\text{other}$); $n=200$ per task. Length-matched: per sample, the three drafts are cut to the shortest before scoring (all writers in Table~\ref{tab:decomp-metrics}). Green / red: significantly above / below zero (95\% CI).}
\label{tab:decomp-long}
\end{table}

\begin{figure}[t]
\centering
\includegraphics[width=\columnwidth]{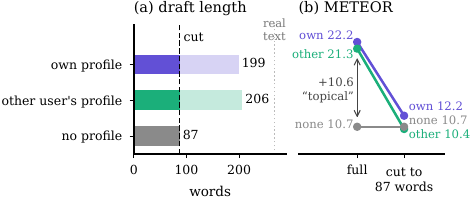}
\caption{Illustrative example: one review by Qwen2.5-7B, typical of Table~\ref{tab:decomp-long}. (a) Draft lengths; solid = the part kept when all three drafts are cut to the shortest. (b) On full drafts, the other user's profile gains +10.6 METEOR, almost as much as the own profile; cut to 87 words, it gains nothing, while the own profile stays 1.8 points ahead.}
\label{fig:toy}
\end{figure}

\paragraph{LongLaMP: the topical share is largely a length effect.}
Table~\ref{tab:decomp-long} decomposes the profile gain for five writers (Figure~\ref{fig:decomp} in Appendix~\ref{app:decomp} for 7B).
Under raw METEOR, a topic-matched other user's profile gives 56--98\% of the gain of the user's own profile at 7B.
This share depends on output length: without a profile the 7B writers produce 53--93 words, against 120--280 with either profile, and METEOR rewards recall.
When the three drafts of each sample are cut to the same length (Figure~\ref{fig:toy}; bottom of Table~\ref{tab:decomp-long}; absolute scores in Table~\ref{tab:decomp-abs}), the topical part is not significantly above zero on abstracts and reviews and small on topic writing ($+0.16$ and $+0.34$), while the user-specific part stays significant in all six 7B cells ($+0.22$ to $+1.62$).
Scores of full drafts agree (Table~\ref{tab:decomp-metrics}, Appendix~\ref{app:decomp}): under BERTScore the other user's profile scores below no profile in five of six 7B cells while the user's own beats it in all six ($+1.0$ to $+4.6$), and under both authorship scores the topical part is never significantly positive.
A topic-matched profile thus mainly makes long-form drafts longer.
The judges agree in direction but weakly: the Llama reference score shows a clear user-specific part only on topic writing ($+0.025$ to $+0.048$ for four of five writers), and Granite saturates on abstracts and reviews (0.88--0.98).
Small writers show some specificity (abstracts for all five) but mostly lack the topical part, so the size trend of \S\ref{sec:agentic} is mostly a trend in producing longer, on-topic drafts, not in imitating the user.

\paragraph{Robustness and a third family.}
The raw-METEOR topical majority holds on the official test split, for Qwen2.5-14B, with the other user found by a dense retriever (Contriever; \citealp{izacard2021unsupervised}), which rarely picks the same user as BM25, and in a second sampling run (Table~\ref{tab:decomp-robust} in Appendix~\ref{app:decomp}). Length-matched, the same picture returns in all of these settings: no topical part on abstracts and reviews, a small one on topic writing, and a positive user-specific part in all 27 cells (22 significant). The same holds for Qwen2.5-72B (AWQ): its raw topical share is 72--89\%, and length-matched the topical part is $+0.00$, $-0.41$ and $+0.61$ while the user-specific part is $+1.25$, $+0.16$ and $+1.33$ (significant on abstracts and topic writing); its total profile gain is smaller than at 7B on all three tasks. Under ROUGE-L, reviews and topic writing stay mostly topical but abstracts do not: ROUGE-L matches exact word sequences and so credits the user's own phrasing more than METEOR, an instance of the metric shaping what counts as personalization (Table~\ref{tab:rouge}; \S\ref{sec:discussion}).
The pattern is weaker for Llama (Appendix~\ref{app:decomp}).

\paragraph{LaMP-4/5/7: target-user profiles outperform other users' profiles.}
On short-form LaMP-4/5/7 (Figure~\ref{fig:decomp}; Table~\ref{tab:decomp-lamp} in Appendix~\ref{app:decomp}), another user's profile rarely helps and often hurts (the topical part is below zero on most rows of all seven writers), while the user's own profile beats it on all three tasks for both 7B writers.

\paragraph{Topic matching does not remove the target-user advantage.}
Because a random other user's best entries may be off-topic for a 10-word headline, we repeated LaMP with a topic-matched other user whose shown entries are about as on-topic as the user's own (Appendix~\ref{app:decomp}).
The user's own profile still wins at 7B on all three tasks (last column of Table~\ref{tab:decomp-lamp}; in a second sampling run Falcon3-7B only on LaMP-4), and the matched user is rarely better than the random one.
The user-specific part also survives a Contriever-matched user (own minus other +2.02 to +4.56, significant on all three tasks for both 7B writers) and appears for Llama-3.1-8B (3/3 tasks) and Qwen2.5-14B (2/3; Appendix~\ref{app:decomp}).

\paragraph{Drafts are less varied than the users.}
At 7B, own-profile drafts spread across users only 0.37--0.75 as widely as the real texts (Style-Embedding) and, in all 24 writer--task cells, stay closer than the real texts to the writer's no-profile style (Appendix~\ref{app:variety}): the model personalizes within its own style.

\paragraph{Relation to ENOUGH.}
ENOUGH's audit \citep{liu2026less} finds content-matched records of other users nearly as useful as the user's own on LaMP; our raw-METEOR LongLaMP results agree, but our length-matched LongLaMP results and our LaMP results do not.
ENOUGH swaps single records inside a learned minimal profile, keeping output lengths comparable; we replace the whole profile and compare with no profile, which is where length enters. The results are compatible: on short LaMP outputs, the user's own records carry signal that another user's full set does not supply.

\paragraph{Takeaway.}
Raw METEOR credits a topic-matched profile with most of the long-form gain, but this is largely a length effect; we recommend reporting the target-user, topic-matched other-user and no-profile conditions, scored with a length-matched or embedding-based metric, not only against the no-profile baseline.

\section{RQ3: Can Judges Tell Users Apart?}
\label{sec:judges}

User-specificity can only be measured, or trained for, if some scorer can tell a user's text from a stranger's on the same topic.
We test this on \emph{real} texts: for each sample, the user's own real text and the real text of the topic-matched other user of \S\ref{sec:decomp} are each scored against the user's profile, and a scorer is correct if it scores the user's text higher.

\begin{table}[t]
\centering
\small
\setlength{\tabcolsep}{3.5pt}
\begin{tabular}{@{}lcccc@{}}
\toprule
Scorer & Abs. & Rev. & Topic & LaMP-4 \\
\midrule
\multicolumn{5}{@{}l}{\emph{LLM judge, profile prompt, query shown}} \\
Llama-3.1-8B & 0.95 & 0.81 & 0.87 & -- \\
Granite-3.3-8B & 0.99 & 0.89 & 0.90 & -- \\
Qwen2.5-7B & 1.00 & 0.94 & 0.94 & -- \\
Qwen2.5-72B & 1.00 & 0.97 & 0.97 & -- \\
\multicolumn{5}{@{}l}{\emph{LLM judge, style only (query hidden)}} \\
Llama-3.1-8B & 0.78 & 0.65 & 0.75 & -- \\
Granite-3.3-8B & 0.88 & 0.70 & 0.81 & -- \\
Qwen2.5-7B & 0.88 & 0.71 & 0.78 & -- \\
Qwen2.5-72B & 0.88 & 0.81 & 0.88 & -- \\
\multicolumn{5}{@{}l}{\emph{LLM judge, pairwise, style only, both orders}} \\
Llama-3.1-8B & 0.62 & 0.55 & 0.57 & -- \\
Granite-3.3-8B & 0.70 & 0.53 & 0.58 & -- \\
Qwen2.5-7B & 0.78 & 0.62 & 0.68 & -- \\
Qwen2.5-72B & 0.93 & 0.79 & 0.87 & -- \\
\multicolumn{5}{@{}l}{\emph{Authorship and style models}} \\
Style-Embedding & 0.56 & 0.88 & 0.86 & 0.56 \\
\quad contrastive & 0.67 & 0.86 & 0.85 & 0.54 \\
LUAR & 0.68 & 0.96 & 0.92 & 0.74 \\
\quad contrastive & \textbf{0.84} & \textbf{0.98} & \textbf{0.97} & \textbf{0.78} \\
\bottomrule
\end{tabular}
\caption{Accuracy at scoring the user's real text above a topic-matched other user's real text (chance 0.5); $n=200$ per LongLaMP task, 490 on LaMP-4. ``Contrastive'' = similarity to the user minus mean similarity to five topic-matched other users.}
\label{tab:judges}
\end{table}

\paragraph{Judges rely more on relevance than style.}
With the query shown, every judge looks excellent (0.81--1.00, Table~\ref{tab:judges}; Figure~\ref{fig:judges} in Appendix~\ref{app:judges}), but the impostor text answers a \emph{different} query, so this mostly tests whether a text answers the query; Qwen2.5-7B gives impostor texts a mean score of 0.06 on abstracts and topic writing.
With the query hidden, accuracy drops to 0.65--0.88 and is lowest on reviews; all judges stay above chance (95\% CI above 0.5), Granite best (mean 0.80) and Llama weakest (0.72).
Asked pairwise which of two texts the user wrote, judges are much weaker (0.53--0.78) and strongly position-biased, picking the real text with probability 0.75--0.97 when it is shown first and 0.21--0.56 when it is shown second. A judge about ten times larger, Qwen2.5-72B (AWQ, 4-bit), is the best LLM judge (style only 0.81--0.88; pairwise 0.79--0.93 with much less position bias) but stays below contrastive LUAR on reviews and topic writing.

\paragraph{Authorship representations distinguish users in these comparisons.}
LUAR, trained to link texts by the same author, does much better on long-form text, and the contrast against five topic-matched other users helps most where style is hardest to see (abstracts, $0.68 \to 0.84$).
It beats every LLM judge, including the 72B judge, on reviews and topic writing. Abstracts, with their formulaic academic style, remain the hardest task; there the 72B judge's pairwise accuracy (0.93) is above LUAR's. On 10-word LaMP-4 headlines all scorers are weaker (LUAR contrastive 0.78).
Both models are weaker against style-matched distractors chosen by the other model, and against distractors they choose themselves they fall as low as 0.04 (Appendix~\ref{app:graded}).
This shows that LUAR separates these users from topic-matched strangers, not that it measures style alone or transfers to other domains; we use contrastive LUAR as the user-specificity metric and reward in \S\ref{sec:training}, with Style-Embedding as an independent check.

\section{RQ4: Training a Small Writer for User-Specificity}
\label{sec:training}

Since the user-specific part of the gain is real but small, the natural next step is to train the writer to enlarge it. We train Qwen2.5-1.5B-Instruct with LoRA \citep{hu2021lora} (rank 16) on training users disjoint from the evaluation samples, and evaluate on the same 200 LongLaMP validation samples or 490 LaMP-4 dev samples.
No design taught the writer user style without a side effect; we report them because each failure isolates a specific trap.
Full offline results are in Appendix~\ref{app:training}.

\paragraph{Offline DPO: the gain was length.}
We build DPO \citep{rafailov2023direct} pairs from the writer's own drafts, preferring the draft written with the user's profile to the draft written with a topic-matched other user's profile if it beats it by at least 1.0 METEOR against $y^\ast$ (``own$\succ$other'', close to MIPO's random-context variant, \citealp{nam2026maximizing}; ``own$\succ$none'' is SSFO-style, \citealp{tang2025ssfo}).
The first version raised METEOR by 3.6--5.1 points on every task, but in 85\% of its pairs (97\% for own$\succ$none) the preferred draft was simply the longer one; the trained writer wrote 205 instead of 125 words on abstracts, and with length matched the gain shrank to +0.13 to +0.67.
Per word, own$\succ$other still beat own$\succ$none, but little of its signal is user-specific.

\paragraph{Length-controlled DPO costs judge score.}
In a second version we scored pairs on drafts cut to equal length and dropped pairs whose lengths differ by more than $1.3\times$.
Length is then under control (within 4 words of the base writer), and length-matched METEOR gains are significant on all three tasks (+0.7 to +1.1 over base), also against a training-free baseline that asks for the user's usual length and against own$\succ$none.
However, the Llama reference score falls by about 0.03 on every task, and length-matched specificity does not rise significantly; Granite confirms the drop on abstracts ($-0.128$) but not on reviews or topic writing.
Supervised fine-tuning and DPO started from it give the largest METEOR and specificity gains with the largest judge loss, whereas a stronger KL pull ($\beta=0.5$) or an NLL anchor (RPO, \citealp{pang2024iterative}) keeps the judge score but loses most of the gain.

\paragraph{Counterfactual GRPO: a penalty hurts, a baseline gets hacked.}
We then moved to online GRPO \citep{shao2024deepseekmath} on LaMP-4, where specificity is clearly present (\S\ref{sec:decomp}), with four rounds of 500 training prompts, four rollouts each with the user's profile (and four with a topic-matched other user's, a new one each round), reward $Q$ = METEOR with the rollout cut to the real text's length, and KL to the base model.
Plain GRPO (reward $Q$ on own rollouts) improves quality per word (+1.95 length-matched METEOR; Table~\ref{tab:grpo} in Appendix~\ref{app:training}) without lengthening headlines or lowering the judge score, but does not raise specificity.
Adding a penalty $-\lambda Q$ on other-user rollouts ($\lambda{=}0.5$) makes things worse: relative to plain GRPO, quality ($-1.04$) and judge score ($-0.024$) fall significantly, and specificity does not rise reliably.
Using the other-user rollouts as the advantage baseline instead, in the spirit of PR2's no-profile baseline \citep{amirizaniani2026learning}, is the only design that raised specificity significantly (+1.96), but by round 4 the writer had learned to \emph{copy} the profile: the share of its 3-grams found in the shown profile rose from 0.019 to 0.281, and the Llama reference score collapsed ($-0.154$).
Rounds 2--3 looked healthy (round 2: specificity +3.18, copy rate 0.040), but choosing them would have been post hoc; copying is simply the cheapest way to look more like the user than like a stranger \citep{gao2023scaling}.

\begin{table}[t]
\centering
\small
\setlength{\tabcolsep}{3pt}
\begin{adjustbox}{max width=\linewidth}
\begin{tabular}{@{}lccc@{}}
\toprule
Ours minus & LaMP-4 & Reviews & Topic \\
\midrule
\multicolumn{4}{@{}l}{\emph{base (untrained writer)}} \\
$U_\text{LUAR}$ & \up{+.0061} & +.0025 & $-$.0030 \\
$U_\text{Style-Emb.}$ & +.0083 & $-$.0058 & $-$.0276 \\
METEOR (lm) & \up{+2.11} & \up{+1.80} & \up{+0.78} \\
BERTScore & \up{+1.41} & $-$0.69 & \dn{$-$2.69} \\
Llama ref & +0.011 & \dn{$-$0.053} & $-$0.017 \\
\multicolumn{4}{@{}l}{\emph{plain METEOR GRPO}} \\
$U_\text{LUAR}$ & +.0030 & $-$.0035 & $-$.0011 \\
METEOR (lm) & $-$0.50 & $-$0.08 & +0.08 \\
\midrule
Words (base $\rightarrow$ ours) & 9.7 $\rightarrow$ 10.1 & 211 $\rightarrow$ 325 & 169 $\rightarrow$ 346 \\
Copied sentences & 0.007 & 0.091 & 0.033 \\
\bottomrule
\end{tabular}
\end{adjustbox}
\caption{GRPO with the user-discriminative LUAR reward and copy guard (``ours''), round chosen on held-out validation users; $n=490$ (LaMP-4) and 200 (LongLaMP). $U$ = contrastive style score. Green / red: significantly above / below zero (95\% CI).}
\label{tab:style}
\end{table}

\paragraph{A user-discriminative reward with a copy guard does not add user style.}
Our last design addresses both failure modes.
The reward is $z(Q) + z(U_\text{LUAR})$, each term normalized separately within the group, where $U_\text{LUAR}$ (\S\ref{sec:setup}) compares the rollout with the user's \emph{unshown} profile entries and real text against five topic-matched other users; sentences whose 3-grams mostly come from the shown profile are removed before scoring, and a fully copied rollout gets the lowest reward of its group, following Authored-Sentence Credit \citep{pham2026copying}.
The training round is chosen on held-out validation users. The copy guard works (0.7--9.1\% of sentences removed as copied, Table~\ref{tab:style}) and quality per word rises, but user style does not.
On LaMP-4, $U_\text{LUAR}$ rises slightly over base (+0.0061) but not over plain METEOR GRPO, and Style-Embedding does not confirm it; on LongLaMP reviews and topic writing, where LUAR recognizes users 97--98\% of the time, $U_\text{LUAR}$ does not move, and all of the METEOR gain is matched by plain GRPO.
Both GRPO arms also wrote long-form drafts longer than the real texts (325 vs 305 words for reviews, 346 vs 274 for topic writing), with a judge loss on reviews ($-0.053$) and a BERTScore loss on topic writing ($-2.69$).
Without the topic-matched contrast, LaMP-4 drafts became longer and lost judge score ($-0.029$ against ours).

During training the style term stayed nearly flat, although its spread between the four rollouts of a query is not small (within-group standard deviation of $U$ about 0.02, comparable to METEOR's 0.02--0.03) and it is uncorrelated with length and METEOR.
A reliability test on the saved rollouts rules out a noisy reward as the explanation.
$U$ computed against the real target text and $U$ computed against unseen profile entries rank the rollouts of a query consistently (within-group Spearman +0.42 to +0.51 on reviews and topic writing) and pick the same best draft twice as often as chance.
The style score is therefore consistent on single drafts, and the failure lies in optimization rather than in the reward.
Because both versions share the other-users term, we repeated the test with the user term alone; agreement rises rather than falls, so the shared term does not explain it.
The negative result also holds at scale: a style-only reward does not meet our criteria for two 3B writers, and our style reward fails for Qwen2.5-7B on all three tasks (Appendix~\ref{app:training}).

\section{Discussion}
\label{sec:discussion}

\paragraph{Evaluation checklist.}
Our results suggest four checks for personalized generation.
(1) Report a topic-matched other-user profile alongside the target-user and no-profile conditions, and score them at matched length, since raw overlap credits the longer profile drafts to topic (\S\ref{sec:decomp}).
(2) Measure style with a contrastive authorship model rather than an LLM judge, which mostly tracks query relevance (\S\ref{sec:judges}).
(3) Report length-matched overlap and the share of copied profile text, and exclude copied text from authorship rewards, since length and copying inflate METEOR and authorship rewards (\S\ref{sec:training}).
(4) Choose training rounds and settings on held-out users.

\section{Conclusion}

We asked where the user is in personalized long-form generation. Swapping the user's profile for a topic-matched other user's shows that the large raw METEOR gain on LongLaMP is mostly a length effect: any profile makes drafts up to five times longer, and once drafts are compared at equal length most of the remaining gain is user-specific, as on short-form LaMP-4/5/7. The user is there, but is a small part of what overlap metrics reward.

Measuring that part needs care. LLM judges up to 72B mostly track query relevance, while a contrastive authorship model separates users better on reviews and topic writing. Rewarding small (1.5B--7B) writers for user style, with a copy guard and training rounds chosen on held-out users, did not make them more user-like. We hope the checklist in \S\ref{sec:discussion} helps future work report gains that reflect the user rather than length or topic.

\section*{Limitations}

Our LongLaMP analyses use 200 samples per task and our LaMP analyses use 500; the LongLaMP test split is used only for the decomposition. Smaller effects may not be detectable at these sample sizes. The writers are at most 7B parameters in most experiments; Qwen2.5-14B and Qwen2.5-72B are evaluated only for the decomposition and in 4-bit precision. Critics are 7B; judges are 8B except one 72B (4-bit) judge in the authorship test. We do not test writers above 7B in the agentic and training experiments, although PerFine found that larger writers gave the largest gains, and the agentic comparison with a 7B writer uses one writer that also serves as its own critic.
The main training experiments use Qwen2.5-1.5B (repeated at 7B for the style reward; 3B writers only in a style-only check) with LoRA, four GRPO rounds and four rollouts per prompt. Rewards were still increasing on LaMP-4 at round 4, so other training schedules or hyperparameters may yield different results. Other users are matched using BM25 or Contriever over queries or profile entries; record-level matching, as in ENOUGH, may change the estimated topical share. The topical share is also smaller for Llama than for Qwen2.5 and Falcon3. Length matching truncates drafts to the shortest of the three (52--92 words at 7B) and so scores openings; BERTScore and the authorship scores, which use full drafts, point the same way. The 3B style-only run raised the authorship score, so our training conclusion applies to the writers and schedules tested.
Our authorship evaluation relies on LUAR and one style-embedding model, both trained primarily on online text; abstracts remain difficult for both. We collect no human judgements: all style conclusions rest on automatic authorship models and LLM judges, validated only on real texts, and a human check of whether readers can tell a user's text from a topic-matched other user's is left to future work. We also do not compare against trained personalization baselines such as PrLM, PR2, C-BPO or CoPe, because our focus is to analyze the gains from standard retrieval rather than to propose a new personalization method. All data are in English.

\section*{Ethics Statement}

LongLaMP and LaMP are built from publicly available text; we use them under their licences and do not attempt to identify users.
Personal writing histories are sensitive even when public: a system that conditions on them can reveal or reproduce a person's text, as our copying results show, so deployed systems need copy guards and consent for the use of a user's history.
Writing that imitates a specific person can be misused for impersonation; our methods add no capability beyond the retrieval baseline, and our main training finding is negative.
Authorship models used as metrics or rewards are also tools for de-anonymization; we use them only to compare a user's texts with others on the same public benchmark.
LLM judges have known biases, including the position bias we measure; we report judge-free metrics alongside them.
We will release only code, prompts, model outputs and the authorship pairs as indices into the public benchmarks.

\section*{Acknowledgments}

This work is partially supported by the Technology Innovation Institute, Abu Dhabi, UAE. This research was supported by the Commonwealth through an Australian Government Research Training Program Scholarship (DOI: \url{https://doi.org/10.82133/C42F-K220}). Computational experiments were conducted on the Wolfpack and CSE HPC GPU clusters, supported by the School of Computer Science and Engineering at UNSW Sydney.

\bibliography{bib}

\appendix

\section{Models per Experiment}
\label{app:models}

\begin{table*}[t]
\centering
\small
\begin{adjustbox}{max width=\textwidth}
\begin{tabular}{@{}lllll@{}}
\toprule
Experiment & Data, $n$ per task & Writer(s) & Critic / selector & Evaluators \\
\midrule
Critique-and-refine & LongLaMP, 200 & Falcon3-3B & Qwen2.5-7B critic & METEOR, ROUGE-L, Llama \\
Evidence planning & LongLaMP, 200 & Falcon3-3B & -- & Llama, METEOR \\
Routing (reviews) & LongLaMP, 157 & Falcon3-3B & Qwen2.5-7B critic & Llama, METEOR \\
Selection, diverse pools & LongLaMP, 200 & Falcon3-3B & Llama, Granite selectors & both judges, METEOR \\
7B writer repeat & LongLaMP, 200 & Qwen2.5-7B & Qwen2.5-7B critic; both judges & both judges, METEOR \\
Size check & LongLaMP, 200 & 7 writers & -- & both judges, METEOR \\
Decomposition & LongLaMP, 200 & Qwen2.5-1.5B/7B, Falcon3-1B/3B/7B & -- & METEOR, ROUGE, BERTScore, LUAR, Style-Emb., both judges \\
Decomposition & LaMP-4/5/7, 500 & 7 writers & -- & METEOR, ROUGE \\
Decomposition, further writers & LongLaMP 200; LaMP 500 & Llama-3.2-3B, Llama-3.1-8B, Qwen2.5-14B; Qwen2.5-72B (LongLaMP) & -- & METEOR, ROUGE \\
Decomposition, test split and dense match & LongLaMP, 200 & Qwen2.5-7B, Falcon3-7B & -- & METEOR \\
Variety across users & LongLaMP, 200 & 8 writers (existing drafts) & -- & Style-Emb., LUAR, 14 style features \\
Judge check & LongLaMP, 200 & real texts & -- & Llama, Granite, Qwen2.5-7B, Qwen2.5-72B \\
Style models & LongLaMP 200, LaMP-4 490 & real texts & -- & LUAR, Style-Embedding \\
Style-matched pairs & LongLaMP, 200 & real texts & -- & LUAR, Style-Emb., Llama, Granite, Qwen2.5-7B \\
Offline DPO & LongLaMP, 200 & Qwen2.5-1.5B + LoRA & -- & METEOR, Llama (Granite on v2) \\
Counterfactual GRPO & LaMP-4, 490 & Qwen2.5-1.5B + LoRA & -- & METEOR, Llama \\
Style GRPO & LaMP-4 490; LongLaMP 200 & Qwen2.5-1.5B/7B + LoRA & -- & LUAR, Style-Emb., METEOR, BERTScore, Llama \\
Style-only GRPO & LongLaMP reviews, 200 & Qwen2.5-1.5B/3B, Falcon3-3B + LoRA & -- & LUAR, Style-Emb., METEOR, Llama \\
\bottomrule
\end{tabular}
\end{adjustbox}
\caption{Which model plays which role in each experiment. All models are the Instruct versions; ``Llama'' and ``Granite'' are the 8B judges.}
\label{tab:permodel}
\end{table*}

Table~\ref{tab:permodel} lists the role of each model in each experiment.

\section{Implementation Details}
\label{app:impl}

\paragraph{Generation and judging.}
Retrieval uses BM25 over profile entries truncated to 250 words, with the query as the query.
The writer generates up to 768 tokens, the critic up to 512 and Knockout up to 256.
Judges see the reference and the response truncated to 700 words and profile entries truncated to 250 words.
A judge score is used only if at least half of the first-token probability mass falls on the digits 0--4; otherwise we parse a short generation and flag the score.
On identical drafts the reference score varied by about 0.002 across runs.
All runs used vLLM with eager execution on NVIDIA L4 GPUs, except the 72B models and the Qwen2.5-7B training runs, which used one H100 NVL or RTX PRO 6000 GPU. Temperature was 0.6 for every writer; other sampling settings followed each model's own generation configuration (for Qwen2.5, top-$p$ 0.8, top-$k$ 20 and repetition penalty 1.1).

\paragraph{Other users.}
LongLaMP: the validation example with the highest BM25 score of its query against the current query, among the top 50, that shares no normalized profile entry with the user; the same user is used for every writer.
LaMP topic-matched user: an inverted-index BM25 over all users' profile entries; it is the other user with the highest mean top-$k$ score for the query, with no shared texts; 10 of 500 LaMP-4 samples had no valid match.

\paragraph{Offline training.}
LoRA rank 16, $\alpha$ 32, all projection matrices; plain PyTorch with PEFT; DPO $\beta=0.1$ (0.5 in one variant), reference model = adapter off; training drafts from 1,500 users per task drawn from a seeded pool of 3,000 LongLaMP training users.
Pairs are kept if the preferred draft beats the other by at least 1.0 METEOR; in v2 the margin is computed on drafts cut to equal length and pairs whose lengths differ by more than $1.3\times$ are dropped (297 own$\succ$none, 744 own$\succ$other and 1,041 combined pairs remain).

\paragraph{GRPO.}
Our own loop (no external RL library): each round, vLLM with the current adapter writes $G=4$ rollouts per prompt at temperature 1.0; rewards are computed on CPU; one on-policy pass with k3 KL to the base model (coefficient 0.04) and learning rate $2\times10^{-5}$; the next round starts from the new adapter.
LaMP-4: 1,000 training users from a 4,000-user training subset, 500 prompts per round; LongLaMP: 300 prompts per round.
Groups with equal rewards are dropped.
The style reward uses LUAR author vectors of the user's real text plus profile entries ranked 5 and below for the query (never shown to the writer) against five topic-matched other users' top entries for the same query; a sentence is removed as copied if at least 50\% of its word 3-grams appear in the shown entries.
The round is chosen on held-out validation users by $U_\text{LUAR} + \text{METEOR}/100$.

\section{Agentic Experiments in Detail}
\begin{figure}[t]
\centering
\includegraphics[width=\columnwidth]{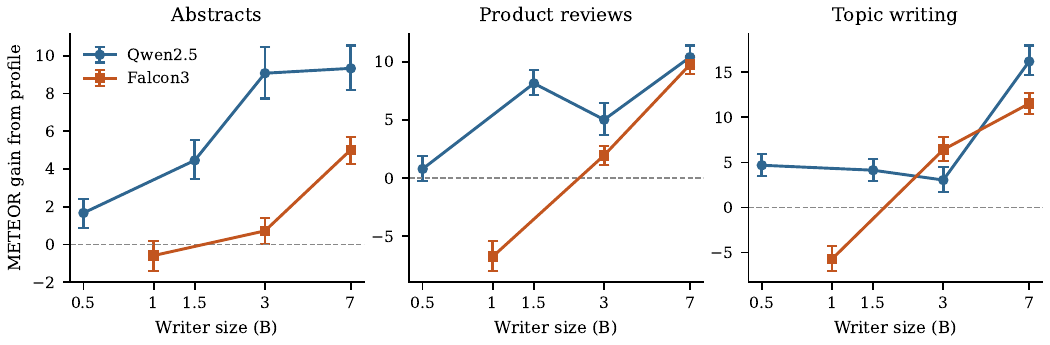}
\caption{Profile use by writer size: METEOR of the retrieval draft minus the no-profile draft, with 95\% intervals, for two families. LongLaMP, 200 samples per task (raw METEOR, so the length effect of \S\ref{sec:decomp} applies).}
\label{fig:size}
\end{figure}
\label{app:agentic}

\begin{table*}[t]
\centering
\small
\begin{tabular}{@{}llccc@{}}
\toprule
Comparison (Falcon3-3B writer unless noted) & Metric & Abstracts & Reviews & Topic \\
\midrule
Critique-and-refine, 3 rounds + Knockout, minus $y_0$ & METEOR & \dn{$-$1.85} & \dn{$-$1.70} & $-$0.59 \\
 & Llama ref & \dn{$-$0.019} & \dn{$-$0.019} & +0.005 \\
\quad same, drafts whose length stayed within 15\% of $y_0$ & Llama ref & \dn{$-$0.024} & \dn{$-$0.039} & +0.007 \\
Best of 3 evidence strategies minus best of 3 same-prompt drafts & Llama ref & +0.003 & +0.005 & +0.010 \\
Pick 1 of 8 drafts by Llama profile score, minus $y_0$ & METEOR & \up{+1.59} & \up{+2.12} & \up{+1.80} \\
\quad Llama picks, Granite scores & Granite ref & $-$0.011 & \up{+0.032} & $-$0.007 \\
\quad Granite picks, Llama scores & Llama ref & \up{+0.010} & +0.011 & +0.004 \\
\quad oracle pick (upper bound) & METEOR & +4.37 & +5.14 & +5.06 \\
6 diverse minus 6 same-prompt candidates (both judges select) & METEOR & \up{+0.54} & $-$0.30 & $-$0.72 \\
\midrule
Profile use: $y_0$ minus no-profile draft, Falcon3-3B & METEOR & \up{+0.72} & \up{+1.96} & \up{+6.41} \\
Profile use: $y_0$ minus no-profile draft, Qwen2.5-7B & METEOR & \up{+9.34} & \up{+10.39} & \up{+16.19} \\
Qwen2.5-7B: refine round 3 minus first draft & METEOR & \up{+0.69} & \dn{$-$0.69} & +0.28 \\
 & Llama ref & +0.002 & $-$0.002 & $-$0.005 \\
\bottomrule
\end{tabular}
\caption{Agentic experiments on LongLaMP ($n=200$ per task; green / red: significantly above / below zero). Critic Qwen2.5-7B-Instruct. Intervals for every cell are in Appendix~\ref{app:full} and the logs we will release.}
\label{tab:agentic}
\end{table*}

\paragraph{Critique-and-refine.}
Revisions shorten and thin the text: the median abstract falls from 102 to 92 words and the median review from 234 to 190.
The critic answers ``no improvement needed'' for 10--32\% of feedback items, and Knockout keeps the old draft in 51--70\% of rounds.
Content advice often comes from the wrong evidence; for example, a surge-protector review was asked for ``historical significance'', taken from the user's book reviews.

\paragraph{Routing item evidence.}
For 157 review samples we found other users' reviews of the same product.
Given to the critic, they make refinement improve its own draft by $+0.024$ [$+0.007$, $+0.043$] in Llama reference score; given to the writer, they pull it toward other users' wording (copied 4-grams rise from 0.6\% to 2.7\%) and lower its first draft by $0.035$.
Routing them to the critic only is the best refinement design ($+0.026$ [$+0.013$, $+0.040$] over no neighbors), but it only ties $y_0$ ($+0.008$ [$-0.007$, $+0.024$]; METEOR $-1.34$).

\paragraph{Evidence planning.}
Beyond the comparison in Table~\ref{tab:agentic}, a draft written with no profile at all scores about the same as $y_0$ on abstracts and reviews for the Falcon3-3B writer, consistent with its small profile use in Figure~\ref{fig:size}.

\section{Training Results in Detail}
\label{app:training}

\begin{table*}[t]
\centering
\small
\begin{adjustbox}{max width=\textwidth}
\begin{tabular}{@{}lccccccl@{}}
\toprule
& \multicolumn{3}{c}{METEOR, length-matched} & \multicolumn{3}{c}{Llama reference score} & \\
\cmidrule(lr){2-4}\cmidrule(lr){5-7}
System minus base & Abs. & Rev. & Topic & Abs. & Rev. & Topic & Specificity (abs.\ / rev.\ / topic) \\
\midrule
DPO own$\succ$other, v1 & +0.67 & \up{+0.60} & +0.13 & $-$0.003 & \dn{$-$0.041} & $-$0.013 & \up{+1.09} / \up{+1.13} / +0.31 \\
DPO own$\succ$other, v2 (length-controlled) & \up{+1.13} & \up{+0.69} & \up{+0.93} & \dn{$-$0.033} & \dn{$-$0.032} & \dn{$-$0.029} & +0.64 / +0.46 / +0.22 \\
DPO own$\succ$\{other, none\}, v2 & \up{+1.54} & \up{+1.35} & \up{+0.86} & \dn{$-$0.048} & \dn{$-$0.052} & \dn{$-$0.039} & \up{+2.19} / \up{+1.01} / $-$0.18 \\
SFT $\rightarrow$ DPO own$\succ$other & \up{+4.70} & \up{+2.37} & \up{+1.16} & \dn{$-$0.116} & \dn{$-$0.157} & \dn{$-$0.052} & \up{+3.01} / \up{+1.09} / \up{+1.06} \\
DPO own$\succ$other, $\beta=0.5$ & +0.28 & \up{+0.38} & +0.19 & $-$0.004 & $-$0.016 & $-$0.018 & +0.39 / $-$0.03 / $-$0.20 \\
DPO own$\succ$other + NLL anchor (RPO) & \up{+0.87} & \up{+0.54} & +0.31 & \dn{$-$0.021} & +0.002 & $-$0.011 & +0.50 / +0.29 / +0.04 \\
\bottomrule
\end{tabular}
\end{adjustbox}
\caption{Offline training on LongLaMP, Qwen2.5-1.5B + LoRA, each minus the untrained writer (base); $n=200$ per task; green / red: significantly above / below zero (95\% CI). Specificity = own minus other-user draft on length-matched METEOR, minus the same for base. v1 also raised raw METEOR by +5.05 / +3.56 / +3.64 but wrote 205 / 254 / 234 words (base 125 / 205 / 176; real texts 144 / 305 / 274). Length-matched values depend on the set of systems compared, so they differ slightly between reports.}
\label{tab:training}
\end{table*}

Table~\ref{tab:training} gives all offline variants.
After length control, the preferred draft of a v2 pair is the longer one in 53--61\% of pairs (85--97\% in v1).
Under Granite, the v2 own$\succ$other writer loses $0.128$ reference score on abstracts (significant), $0.014$ on reviews and $0.024$ on topic writing (both not significant).
Supervised fine-tuning on the real texts has Llama reference scores of 0.600 / 0.457 / 0.361 against 0.709 / 0.602 / 0.401 for base, and drops under Granite as well.
\begin{table}[t]
\centering
\small
\setlength{\tabcolsep}{3pt}
\begin{adjustbox}{max width=\linewidth}
\begin{tabular}{@{}lcccc@{}}
\toprule
Round 4 minus base & METEOR (lm) & Spec. & Llama ref & Copy \\
\midrule
METEOR reward & \up{+1.95} & +0.61 & +0.011 & 0.034 \\
+ other-user penalty & +0.69 & +0.72 & $-$0.006 & 0.056 \\
other-user baseline & +0.99 & \up{+1.96} & \dn{$-$0.154} & 0.281 \\
\bottomrule
\end{tabular}
\end{adjustbox}
\caption{Counterfactual GRPO on LaMP-4 ($n=490$). Spec.\ = own minus topic-matched-user draft, length-matched METEOR. Copy = share of the draft's 3-grams found in the shown profile (base 0.014--0.019).}
\label{tab:grpo}
\end{table}

In counterfactual GRPO (Table~\ref{tab:grpo}), the other-user-penalty arm reached its highest specificity at round 3, but our rule, fixed before the run, used the final round, and its copy rate rose from 0.016 to 0.056.

\begin{table}[t]
\centering
\small
\setlength{\tabcolsep}{3pt}
\begin{adjustbox}{max width=\linewidth}
\begin{tabular}{@{}lccccc@{}}
\toprule
Writer & $U_\text{LUAR}$ & $U_\text{Weg}$ & METEOR & Llama & Copied \\
\midrule
Qwen2.5-1.5B & +0.003 & +0.030 & \up{+0.82} & \dn{$-$0.080} & 0.065 \\
Qwen2.5-3B & \up{+0.018} & +0.036 & \up{+0.80} & $-$0.008 & 0.185 \\
Falcon3-3B & \up{+0.010} & $-$0.000 & \up{+1.14} & $-$0.014 & 0.042 \\
\bottomrule
\end{tabular}
\end{adjustbox}
\caption{Style-only GRPO on LongLaMP reviews ($n=200$): the style score $U$ is the only reward, eight rounds, each writer minus its untrained version. METEOR is length-matched. Copied = share of sentences mostly taken from the shown profile (untrained: 0.017, 0.147, 0.011).}
\label{tab:style-only}
\end{table}

\paragraph{Style-only reward and 3B writers.}
To test whether the style score can be learned at all, we trained with $U$ as the only reward for eight rounds on reviews, for Qwen2.5-1.5B and for two 3B writers (Table~\ref{tab:style-only}). The rule fixed before the runs required a LUAR gain, a positive Style-Embedding change and a copied share of at most 0.10. The 1.5B writer does not raise LUAR and loses judge score. Both 3B writers raise LUAR significantly, but Qwen2.5-3B does so while copying more (0.185 of sentences), and Falcon3-3B's gain is not confirmed by Style-Embedding. No writer passes.

\begin{table}[t]
\centering
\small
\setlength{\tabcolsep}{2.5pt}
\begin{adjustbox}{max width=\linewidth}
\begin{tabular}{@{}llccccc@{}}
\toprule
Task & vs. & $U_\text{LUAR}$ & $U_\text{Weg}$ & METEOR & Llama & Copied \\
\midrule
LaMP-4 & base & +0.001 & $-$0.003 & +0.07 & $-$0.005 & \multirow{2}{*}{0.013} \\
 & METEOR & $-$0.001 & $-$0.007 & \dn{$-$0.56} & $-$0.001 & \\
Reviews & base & \up{+0.013} & +0.008 & \up{+0.43} & $-$0.004 & \multirow{2}{*}{0.085} \\
 & METEOR & +0.002 & +0.004 & +0.10 & +0.014 & \\
Topic & base & +0.006 & \up{+0.050} & \up{+0.79} & \dn{$-$0.046} & \multirow{2}{*}{0.250} \\
 & METEOR & \up{+0.008} & \up{+0.029} & +0.19 & \dn{$-$0.040} & \\
\bottomrule
\end{tabular}
\end{adjustbox}
\caption{Style-reward GRPO with Qwen2.5-7B (same setup and pre-registered criteria as the 1.5B runs): ours minus the untrained writer (base) and minus plain METEOR GRPO, each at its round chosen on validation users. METEOR is length-matched; Copied = share of our drafts' sentences mostly taken from the profile ($\le$0.10 required). $n=490$ (LaMP-4) and 200.}
\label{tab:grpo7b}
\end{table}

\paragraph{7B writer.}
To test whether the negative result is a matter of scale, we repeated the style-reward GRPO and the plain METEOR GRPO with Qwen2.5-7B, with all settings and the pre-registered criteria unchanged (Table~\ref{tab:grpo7b}). On LaMP-4 the style reward changes nothing and loses METEOR against plain GRPO. On reviews it raises LUAR over the untrained writer, but no more than plain GRPO does. On topic writing it raises both style scores over plain GRPO, but a quarter of its sentences are copied from the profile and the judge score falls. No task passes, so the 1.5B result holds at 7B.

\paragraph{Further numbers.}
Per word, the first-version own$\succ$other writer beats own$\succ$none by +2.55 / +1.09 / +0.17 length-matched METEOR (abstracts / reviews / topic writing).
In the style-score reliability test, the two versions of $U$ have 95\% lower bounds above 0.36 for the within-group Spearman correlation, choose the same best draft in 50--57\% of groups (chance 25\%), and the version against unseen profile entries ranks the real text above all four drafts in 80--92\% of groups; with the user term alone, the Spearman correlation is $+0.68$ on reviews and $+0.60$ on topic writing.

\section{Full Decomposition Results}
\label{app:decomp}

\begin{figure}[t]
\centering
\includegraphics[width=\columnwidth]{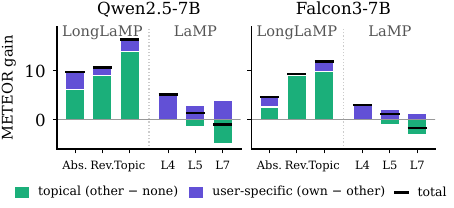}
\caption{Decomposition of the profile gain at 7B (METEOR; numbers in Tables~\ref{tab:decomp-long} and~\ref{tab:decomp-lamp}). Under raw METEOR most of the LongLaMP gain looks topical (length-matched numbers in Table~\ref{tab:decomp-long}); on LaMP another user's profile helps little or hurts, and the gain is user-specific. LaMP bars use a random other user.}
\label{fig:decomp}
\end{figure}

\begin{table}[t]
\centering
\small
\setlength{\tabcolsep}{3pt}
\begin{adjustbox}{max width=\linewidth}
\begin{tabular}{@{}llcccc@{}}
\toprule
Writer & Task & Total & Top. & Spec. & Spec.\ (m.) \\
\midrule
Qwen2.5-7B & LaMP-4 & \up{+5.12} & $-$0.27 & \up{+5.39} & \up{+4.50} \\
 & LaMP-5 & +1.37 & \dn{$-$1.47} & \up{+2.84} & \up{+2.81} \\
 & LaMP-7 & $-$0.93 & \dn{$-$4.87} & \up{+3.94} & \up{+2.24} \\
Falcon3-7B & LaMP-4 & \up{+2.98} & $-$0.13 & \up{+3.10} & \up{+3.12} \\
 & LaMP-5 & +1.14 & $-$1.06 & \up{+2.20} & \up{+2.88} \\
 & LaMP-7 & \dn{$-$1.72} & \dn{$-$3.06} & \up{+1.34} & \up{+1.53} \\
\bottomrule
\end{tabular}
\end{adjustbox}
\caption{LaMP decomposition at 7B, METEOR ($n=500$; LaMP-4 matched user $n=490$). Total = own $-$ none; Top.\ and Spec.\ use a random other user; Spec.\ (m.) = own $-$ topic-matched user. All writers are in Table~\ref{tab:decomp-lamp-full}.}
\label{tab:decomp-lamp}
\end{table}

\begin{table*}[t]
\centering
\small
\begin{tabular}{@{}lccccccccc@{}}
\toprule
& \multicolumn{3}{c}{LaMP-4} & \multicolumn{3}{c}{LaMP-5} & \multicolumn{3}{c}{LaMP-7} \\
\cmidrule(lr){2-4}\cmidrule(lr){5-7}\cmidrule(lr){8-10}
Writer & Top. & Spec. & Spec.\,(m.) & Top. & Spec. & Spec.\,(m.) & Top. & Spec. & Spec.\,(m.) \\
\midrule
Qwen2.5-0.5B & $-$0.21 & \up{+1.79} & \up{+1.97} & \dn{$-$5.50} & +0.57 & +0.29 & \dn{$-$3.24} & +1.16 & +0.61 \\
Qwen2.5-1.5B & \dn{$-$0.73} & \up{+1.45} & \up{+1.29} & \dn{$-$5.74} & +0.76 & $-$0.20 & \dn{$-$6.48} & +1.05 & +0.68 \\
Qwen2.5-3B & \dn{$-$1.38} & \up{+3.90} & \up{+3.11} & \dn{$-$3.53} & \up{+2.72} & +1.05 & \up{+3.55} & \up{+2.71} & +1.02 \\
Qwen2.5-7B & $-$0.27 & \up{+5.39} & \up{+4.50} & \dn{$-$1.47} & \up{+2.84} & \up{+2.81} & \dn{$-$4.87} & \up{+3.94} & \up{+2.24} \\
Falcon3-1B & $-$0.59 & \up{+0.75} & +0.73 & \dn{$-$3.08} & \up{+2.49} & +1.26 & \dn{$-$5.86} & +1.02 & $-$0.29 \\
Falcon3-3B & \dn{$-$1.45} & \up{+2.54} & \up{+2.21} & $-$1.26 & +1.42 & \up{+2.04} & \dn{$-$3.44} & $-$0.40 & \dn{$-$1.25} \\
Falcon3-7B & $-$0.13 & \up{+3.10} & \up{+3.12} & $-$1.06 & \up{+2.20} & \up{+2.88} & \dn{$-$3.06} & \up{+1.34} & \up{+1.53} \\
Qwen2.5-14B (AWQ) & +0.04 & \up{+5.37} & \up{+4.39} & \dn{$-$2.04} & \up{+1.79} & +0.93 & \up{+2.76} & \up{+3.62} & \up{+2.23} \\
Llama-3.2-3B & \dn{$-$1.55} & \up{+3.18} & \up{+2.30} & \dn{$-$3.65} & \up{+4.73} & \up{+3.68} & \dn{$-$6.22} & \up{+4.69} & \up{+2.28} \\
Llama-3.1-8B & +0.86 & \up{+3.93} & \up{+2.75} & \dn{$-$3.46} & \up{+3.25} & \up{+2.22} & \up{+2.37} & \up{+3.39} & \up{+3.10} \\
\bottomrule
\end{tabular}
\caption{LaMP decomposition for all ten writers, METEOR. Top.\ and Spec.\ with a random other user ($n=500$); Spec.\,(m.) = own minus topic-matched user ($n=500$; LaMP-4 $n=490$). Green / red: significantly above / below zero (95\% CI). ROUGE-1 and ROUGE-L tables will be in the released logs.}
\label{tab:decomp-lamp-full}
\end{table*}

\begin{table*}[t]
\centering
\small
\begin{tabular}{@{}lccccccccc@{}}
\toprule
& \multicolumn{3}{c}{Abstracts} & \multicolumn{3}{c}{Reviews} & \multicolumn{3}{c}{Topic writing} \\
\cmidrule(lr){2-4}\cmidrule(lr){5-7}\cmidrule(lr){8-10}
Writer & Top. & Spec. & Share & Top. & Spec. & Share & Top. & Spec. & Share \\
\midrule
\multicolumn{10}{@{}l}{\emph{Official test split, BM25-matched user}} \\
Qwen2.5-7B & \up{+5.78} & \up{+4.03} & 59\% & \up{+9.50} & \up{+0.72} & 93\% & \up{+14.13} & \up{+1.46} & 91\% \\
Falcon3-7B & \up{+3.19} & \up{+1.84} & 63\% & \up{+9.87} & +0.58 & 94\% & \up{+11.09} & +0.73 & 94\% \\
\multicolumn{10}{@{}l}{\emph{Validation, dense (Contriever) match}} \\
Qwen2.5-7B & \up{+5.16} & \up{+4.53} & 53\% & \up{+9.21} & \up{+1.50} & 86\% & \up{+13.96} & \up{+2.47} & 85\% \\
Falcon3-7B & \up{+2.53} & \up{+2.17} & 54\% & \up{+9.06} & +0.30 & 97\% & \up{+10.63} & \up{+1.28} & 89\% \\
\multicolumn{10}{@{}l}{\emph{Validation, BM25 match, further writers}} \\
Qwen2.5-14B (AWQ) & \up{+5.78} & \up{+2.24} & 72\% & \up{+8.04} & \up{+0.86} & 90\% & \up{+8.14} & \up{+1.79} & 82\% \\
Qwen2.5-72B (AWQ) & \up{+4.85} & \up{+1.90} & 72\% & \up{+5.94} & +0.74 & 89\% & \up{+5.24} & \up{+1.79} & 75\% \\
Llama-3.2-3B & \up{+4.67} & \up{+3.71} & 56\% & \up{+4.51} & \up{+1.28} & 78\% & \dn{$-$1.12} & \up{+1.53} & -- \\
Llama-3.1-8B & \up{+3.31} & \up{+4.43} & 43\% & \up{+1.31} & \up{+0.94} & 58\% & \up{+1.85} & \up{+2.01} & 48\% \\
\bottomrule
\end{tabular}
\caption{LongLaMP decomposition beyond Table~\ref{tab:decomp-long}, METEOR, $n=200$ per task. Top.\ = other $-$ none, Spec.\ = own $-$ other, Share = topical share of the total gain (-- where the total is not positive). The dense match is the validation example whose request is closest under Contriever (mean pooling, dot product), with the same exclusion rule as the BM25 match; own and none drafts are those of Table~\ref{tab:decomp-long}. Green / red: significantly above / below zero (95\% CI).}
\label{tab:decomp-robust}
\end{table*}

\begin{table*}[t]
\centering
\small
\setlength{\tabcolsep}{4pt}
\begin{tabular}{@{}llcccccccc@{}}
\toprule
& & \multicolumn{2}{c}{METEOR (length-m.)} & \multicolumn{2}{c}{BERTScore} & \multicolumn{2}{c}{LUAR $U$ ($\times$100)} & \multicolumn{2}{c}{Style-Emb.\ $U$ ($\times$100)} \\
\cmidrule(lr){3-4}\cmidrule(lr){5-6}\cmidrule(lr){7-8}\cmidrule(lr){9-10}
Writer & Task & Top. & Spec. & Top. & Spec. & Top. & Spec. & Top. & Spec. \\
\midrule
Qwen2.5-7B & Abstracts & +0.06 & \up{+1.40} & \dn{$-$1.89} & \up{+4.60} & $-$0.22 & \up{+0.63} & $-$0.27 & +0.25 \\
 & Reviews & \dn{$-$0.24} & \up{+0.46} & \dn{$-$0.77} & \up{+3.03} & \dn{$-$0.74} & \up{+1.45} & $-$2.48 & \up{+2.60} \\
 & Topic & +0.16 & \up{+1.34} & \dn{$-$2.81} & \up{+4.23} & \dn{$-$2.67} & \up{+2.30} & $-$2.43 & +2.00 \\
Falcon3-7B & Abstracts & $-$0.44 & \up{+1.62} & \dn{$-$1.53} & \up{+2.56} & \dn{$-$0.26} & \up{+0.46} & $-$0.31 & \up{+0.48} \\
 & Reviews & \dn{$-$0.29} & \up{+0.22} & +0.04 & \up{+1.00} & $-$0.52 & \up{+0.72} & +0.02 & +0.19 \\
 & Topic & \up{+0.34} & \up{+0.60} & \dn{$-$2.21} & \up{+1.84} & \dn{$-$0.93} & \up{+2.15} & +0.45 & \up{+2.34} \\
Falcon3-3B & Abstracts & \dn{$-$0.48} & \up{+1.67} & \dn{$-$0.85} & \up{+2.66} & $-$0.15 & \up{+0.56} & +0.10 & +0.14 \\
 & Reviews & \dn{$-$0.30} & \up{+0.52} & \dn{$-$1.47} & \up{+1.19} & +0.08 & \up{+0.73} & +0.23 & $-$0.52 \\
 & Topic & \up{+0.70} & \up{+0.70} & \dn{$-$1.24} & \up{+2.98} & +0.46 & \up{+2.57} & $-$0.92 & +1.52 \\
Qwen2.5-1.5B & Abstracts & \dn{$-$0.84} & \up{+0.80} & \dn{$-$3.44} & \up{+2.87} & \dn{$-$0.47} & \up{+0.30} & +0.04 & $-$0.20 \\
 & Reviews & \dn{$-$0.45} & +0.07 & \dn{$-$2.83} & \up{+1.93} & $-$0.46 & +0.49 & $-$0.95 & $-$0.48 \\
 & Topic & \dn{$-$0.39} & \up{+0.34} & $-$1.22 & +0.91 & \dn{$-$0.86} & \up{+1.16} & $-$1.79 & +0.90 \\
Falcon3-1B & Abstracts & \dn{$-$0.68} & \up{+1.34} & \dn{$-$2.45} & \up{+2.32} & $-$0.04 & \up{+0.47} & $-$0.13 & +0.05 \\
 & Reviews & \up{+0.21} & +0.06 & \dn{$-$1.93} & +0.63 & +0.34 & $-$0.21 & +0.46 & $-$1.02 \\
 & Topic & +0.23 & +0.15 & +0.59 & +0.52 & \dn{$-$1.75} & \up{+1.69} & $-$1.12 & +1.14 \\
\bottomrule
\end{tabular}
\caption{LongLaMP decomposition of Table~\ref{tab:decomp-long} under four further scores (same drafts, BM25-matched user, $n=200$ per task; a few drafts without a style score are dropped, $n\ge 187$). Top.\ = other $-$ none, Spec.\ = own $-$ other. Length-matched METEOR cuts the three drafts of each sample to the shortest; BERTScore is rescaled F1 ($\times$100, RoBERTa-large); LUAR and Style-Embedding $U$ are the contrastive authorship scores of \S\ref{sec:judges}. Green / red: significantly above / below zero (95\% CI).}
\label{tab:decomp-metrics}
\end{table*}

\begin{table*}[t]
\centering
\small
\setlength{\tabcolsep}{4pt}
\begin{tabular}{@{}llccccccccc@{}}
\toprule
& & \multicolumn{3}{c}{Words} & \multicolumn{3}{c}{METEOR (full drafts)} & \multicolumn{3}{c}{METEOR (length-matched)} \\
\cmidrule(lr){3-5}\cmidrule(lr){6-8}\cmidrule(lr){9-11}
Writer & Task & Own & Other & None & Own & Other & None & Own & Other & None \\
\midrule
Qwen2.5-7B & Abstracts & 124 & 123 & 69 & 30.41 & 26.82 & 20.71 & 22.16 & 20.76 & 20.70 \\
 & Reviews & 197 & 194 & 78 & 20.96 & 19.22 & 10.25 & 10.44 & 9.98 & 10.22 \\
 & Topic & 275 & 281 & 53 & 23.99 & 21.48 & 7.56 & 9.01 & 7.67 & 7.51 \\
Falcon3-7B & Abstracts & 129 & 127 & 93 & 28.20 & 26.12 & 23.50 & 24.59 & 22.97 & 23.40 \\
 & Reviews & 174 & 170 & 65 & 17.91 & 17.68 & 8.55 & 8.42 & 8.19 & 8.48 \\
 & Topic & 220 & 208 & 69 & 21.33 & 19.30 & 9.42 & 10.16 & 9.56 & 9.22 \\
Falcon3-3B & Abstracts & 106 & 101 & 106 & 25.35 & 22.95 & 24.19 & 23.41 & 21.75 & 22.22 \\
 & Reviews & 230 & 236 & 190 & 19.79 & 19.54 & 17.64 & 15.92 & 15.40 & 15.70 \\
 & Topic & 269 & 273 & 172 & 21.82 & 20.59 & 14.08 & 14.12 & 13.42 & 12.72 \\
Qwen2.5-1.5B & Abstracts & 126 & 115 & 79 & 24.44 & 21.78 & 19.89 & 18.64 & 17.84 & 18.68 \\
 & Reviews & 216 & 206 & 81 & 19.21 & 17.69 & 9.81 & 9.15 & 9.08 & 9.52 \\
 & Topic & 172 & 183 & 118 & 15.43 & 15.92 & 12.50 & 9.02 & 8.67 & 9.06 \\
Falcon3-1B & Abstracts & 126 & 125 & 119 & 25.02 & 23.53 & 24.45 & 23.06 & 21.72 & 22.40 \\
 & Reviews & 84 & 77 & 159 & 8.03 & 7.81 & 15.16 & 4.59 & 4.53 & 4.32 \\
 & Topic & 109 & 96 & 196 & 9.82 & 8.68 & 16.01 & 5.01 & 4.87 & 4.64 \\
\bottomrule
\end{tabular}
\caption{Mean scores behind the LongLaMP decomposition (same drafts as Table~\ref{tab:decomp-long}, BM25-matched other user, $n=200$ per task). Own / Other / None = drafts written with the target user's profile, a topic-matched other user's profile, or no profile. Length-matched: per sample, the three drafts are cut to the shortest of the three. The real texts have 144 (abstracts), 305 (reviews) and 274 (topic) words on average.}
\label{tab:decomp-abs}
\end{table*}
The LongLaMP pattern is weaker for Llama: Llama-3.1-8B gains less from the profile, only 43--58\% of its gain is topical, and it gains more than Llama-3.2-3B only on topic writing, so the size trend of Figure~\ref{fig:size} does not hold in this family.
Table~\ref{tab:decomp-abs} gives the absolute scores and draft lengths behind the decomposition. Table~\ref{tab:decomp-metrics} repeats the LongLaMP decomposition with length-matched METEOR, BERTScore and both authorship scores: the user-specific part is positive in almost every cell, while the topical part is mostly negative under BERTScore and never significantly positive under either authorship score.
Table~\ref{tab:decomp-lamp-full} gives the LaMP decomposition for every writer, and Table~\ref{tab:decomp-robust} the LongLaMP checks on the test split, with a dense match and with further writers.
Most topical cells are negative: another user's profile hurts relative to no profile on short-form tasks, except for Qwen2.5-3B on LaMP-7.

\begin{table}[t]
\centering
\small
\setlength{\tabcolsep}{2.5pt}
\begin{adjustbox}{max width=\linewidth}
\begin{tabular}{@{}llccccc@{}}
\toprule
Writer & Task & $n$ & Total & Top. & Spec. & Share \\
\midrule
Qwen2.5-7B & Abstracts & 200 & \up{+4.43} & \up{+0.87} & \up{+3.56} & 20\% \\
 & Reviews & 200 & \up{+4.70} & \up{+3.16} & \up{+1.55} & 67\% \\
 & Topic & 200 & \up{+6.43} & \up{+4.04} & \up{+2.40} & 63\% \\
 & LaMP-4 & 500 & \up{+3.47} & \dn{$-$1.02} & \up{+4.49} & $<$0 \\
 & LaMP-5 & 500 & \up{+2.52} & $-$0.77 & \up{+3.29} & $<$0 \\
 & LaMP-7 & 500 & \dn{$-$4.32} & \dn{$-$7.02} & \up{+2.70} & -- \\
Falcon3-7B & Abstracts & 200 & \up{+1.50} & $-$0.27 & \up{+1.77} & $<$0 \\
 & Reviews & 200 & \up{+4.62} & \up{+4.13} & \up{+0.49} & 89\% \\
 & Topic & 200 & \up{+4.16} & \up{+2.89} & \up{+1.26} & 70\% \\
 & LaMP-4 & 500 & \up{+1.80} & \dn{$-$0.85} & \up{+2.64} & $<$0 \\
 & LaMP-5 & 500 & $-$0.24 & \dn{$-$2.78} & \up{+2.54} & -- \\
 & LaMP-7 & 500 & \dn{$-$4.69} & \dn{$-$5.59} & +0.90 & -- \\
\bottomrule
\end{tabular}
\end{adjustbox}
\caption{Decomposition at 7B with ROUGE-L instead of METEOR (same drafts; LongLaMP with the BM25-matched user, LaMP with a random other user). Share = topical share of the total (-- where the total is not positive). Green / red: significantly above / below zero (95\% CI).}
\label{tab:rouge}
\end{table}

Under ROUGE-L (Table~\ref{tab:rouge}) the LaMP pattern is unchanged, and reviews and topic writing stay mostly topical (63--89\%). Abstracts differ: ROUGE-L, which rewards longest common subsequences, assigns most of the gain to the user (topical share 20\% for Qwen2.5-7B and below zero for Falcon3-7B), whereas METEOR, which also credits stems and synonyms, assigns 56--63\% to the topic. Like METEOR, ROUGE-L compares unequal-length drafts here, so its topical shares for reviews and topic writing carry the same length confound as raw METEOR's (Table~\ref{tab:decomp-metrics}).

\paragraph{Topic-matched LaMP users.}
The topic-matched other user's shown entries are about as on-topic as the user's own: mean BM25 score of the top 4 entries 16.4 vs 14.8 for the user on LaMP-4, 13.9 vs 8.4 on LaMP-7 and 59.0 vs 67.8 on LaMP-5.

\section{Variety Across Users}
\label{app:variety}

\paragraph{Setup.}
Following tests of graded diversity in persona simulations \citep{weatherhead2026imperfectly}, we use the existing own-profile and no-profile drafts of eight writers (Falcon3-1B/3B/7B, Qwen2.5-1.5B/7B/14B, Llama-3.2-3B, Llama-3.1-8B) on the 200 LongLaMP samples per task; nothing new is generated. For each writer and sample, the real text and both drafts are cut to the same number of words (the shortest, at most 200; samples under 20 words are dropped). Each text gets a Style-Embedding vector, a LUAR vector and 14 style features: mean and standard deviation of sentence length, word length, lexical diversity (moving-average type-token ratio over 50 words, MATTR-50), commas, exclamation and question marks, line breaks, uppercase share, first-person pronouns, contractions, informal markers, typo rate (words missing from an English word list) and Flesch reading ease. Intervals are 95\% bootstrap intervals over users.

\paragraph{Measures.}
\emph{Spread} is the mean squared distance of the users' vectors to their mean; the \emph{spread ratio} divides the spread of the own-profile drafts by that of the real texts (1 = as varied as the users), and the \emph{recovered share} is (own $-$ none) / (real $-$ none). \emph{Calibration} is, per feature, the slope of the draft's feature on the user's profile mean of that feature, divided by the same slope for the real text, over the features whose real-text slope is significantly positive. \emph{Drift} is the Style-Embedding similarity to the centroid of the writer's no-profile drafts, own-profile draft minus real text. We also compare feature correlations across users and the feature means of drafts and real texts.

\begin{table}[t]
\centering
\small
\setlength{\tabcolsep}{2.5pt}
\begin{adjustbox}{max width=\linewidth}
\begin{tabular}{llcccccc}
\toprule
Task & Writer & Ratio & Recov. & Calib. & Drift & Typo & Contr. \\
\midrule
Abs. & Qwen & 0.61 & 0.42 & 0.75 & +0.19 & $-$0.008 & +0.00 \\
 & Falcon & 0.46 & 0.23 & 0.56 & +0.17 & $-$0.008 & +0.12 \\
Rev. & Qwen & 0.43 & 0.23 & 0.38 & +0.57 & $-$0.008 & +0.42 \\
 & Falcon & 0.37 & 0.18 & 0.39 & +0.60 & $-$0.008 & +1.03 \\
Topic & Qwen & 0.75 & $-$0.17 & 0.83 & +0.36 & $-$0.006 & +1.02 \\
 & Falcon & 0.48 & $-$0.05 & 0.78 & +0.46 & $-$0.007 & +4.32 \\
\bottomrule
\end{tabular}
\end{adjustbox}
\caption{Variety of own-profile drafts of the 7B writers (Qwen2.5-7B, Falcon3-7B) relative to the users' real texts. \textbf{Ratio}: spread of the drafts across users divided by the spread of the real texts (Style-Embedding; 1 = as varied as the users). \textbf{Recov.}: share of the missing variety that the profile restores. \textbf{Calib.}: median ratio of draft to real-text slopes over eligible style features (1 = as graded as the user). \textbf{Drift}: similarity to the writer's own no-profile style, draft minus real text. \textbf{Typo, Contr.}: draft minus real text, typos per word and contractions per 100 words. Across all eight writers: Ratio 0.23--0.75 (all upper bounds $<0.9$), Recov.\ $-$0.17--0.42, Calib.\ 0.13--0.87, Drift 0.13--0.68 (all lower bounds $>0$), Typo always $<0$.}
\label{tab:variety}
\end{table}
\begin{figure*}[t]
\centering
\includegraphics[width=\textwidth]{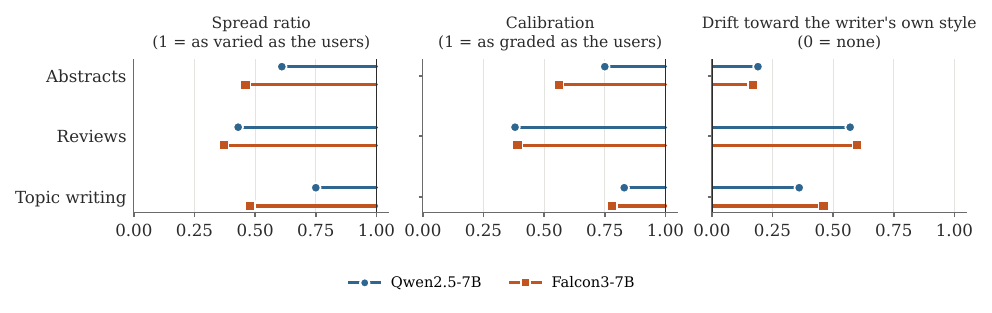}
\caption{Variety of own-profile drafts relative to the users' real texts, for the two 7B writers (values of Table~\ref{tab:variety}). Each line starts at the value a user-like writer would have (1 for spread ratio and calibration, 0 for drift) and ends at the writer's value.}
\label{fig:variety}
\end{figure*}

\paragraph{Results.}
For every writer and task, the own-profile drafts vary less across users than the real texts (Table~\ref{tab:variety}); LUAR gives the same direction with milder ratios (0.65--0.94). The profile adds variety on abstracts and reviews, but on topic writing it adds none for Qwen2.5 and Falcon3; only the Llama writers gain there (recovered 0.34--0.39). The drafts are closer than the real texts to the writer's own no-profile style in all 24 writer--task cells. Calibration depends on the task: on reviews the 7B drafts change about 0.4 as much as the users when the profile changes, while on abstracts and topic writing they reach 0.56--0.83. Drafts have fewer typos than the users in all cells, yet more contractions on topic writing (all writers) and reviews (six of eight), so their informality is the model's own rather than the user's. Correlations between features match those of real text (no significant difference for the 7B writers), and informal markers are not consistently rarer than in real text.

\section{Judge and Authorship Accuracy}
\label{app:judges}
\begin{figure*}[t]
\centering
\includegraphics[width=\textwidth]{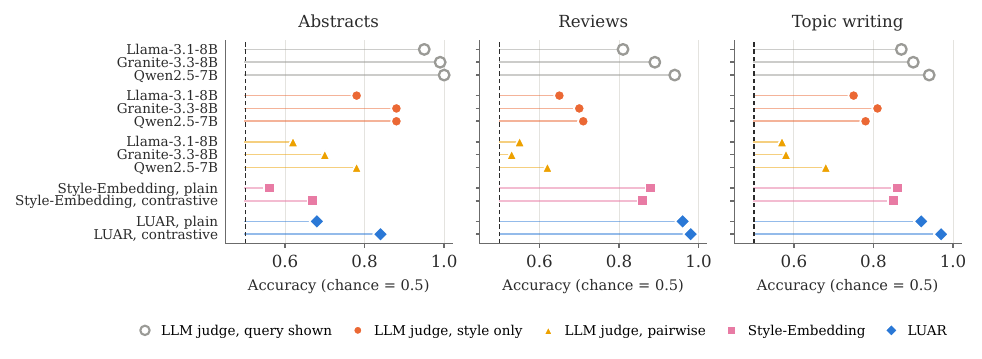}
\caption{Accuracy at scoring the user's real text above a topic-matched other user's real text (dashed line: chance, 0.5); $n=200$ per task. Open gray markers: LLM judges with the query shown, which mostly check whether a text answers the query. Filled markers: judges that see style only (pointwise or pairwise) and two authorship models; ``contrastive'' = similarity to the user minus mean similarity to five topic-matched other users. LaMP-4 values are in Table~\ref{tab:judges}.}
\label{fig:judges}
\end{figure*}

Figure~\ref{fig:judges} shows the values of Table~\ref{tab:judges} for the three LongLaMP tasks.

\section{Style-Matched Authorship Pairs}
\label{app:graded}

For the same 200 users per task, we pair the user's real text with a real text by another user and ask the scorer which one the user wrote. Both texts are cut to the same length (at most 220 words). We compare three distractors: a random other user, the topic-matched user of \S\ref{sec:decomp}, and a style-matched user. The style-matched user is chosen among the 50 most similar requests (no shared profile entry) as the one whose text the \emph{other} style model scores closest to the user's profile, so the scorer under test did not choose its distractor.

A first design chose the hard distractor by 14 interpretable style features (sentence length, punctuation, contractions, typos and similar). It was not harder than the topic-matched distractor for any scorer, so we replaced it with the cross-model choice. Because this design followed that result, we treat it as exploratory.

\begin{table}[t]
\centering
\small
\setlength{\tabcolsep}{3pt}
\begin{adjustbox}{max width=\linewidth}
\begin{tabular}{lcccccc}
\toprule
 & \multicolumn{2}{c}{Abstracts} & \multicolumn{2}{c}{Reviews} & \multicolumn{2}{c}{Topic} \\
\cmidrule(lr){2-3}\cmidrule(lr){4-5}\cmidrule(lr){6-7}
Scorer & Topic & Style & Topic & Style & Topic & Style \\
\midrule
LUAR & 0.71 & 0.68 & 0.95 & 0.95 & 0.94 & 0.91 \\
LUAR contr. & 0.81 & 0.81 & 0.95 & \dn{0.90} & 0.96 & \dn{0.92} \\
Style-Emb. & 0.48 & 0.42 & 0.89 & \dn{0.68} & 0.83 & \dn{0.70} \\
Style-Emb. contr. & 0.66 & \dn{0.54} & 0.84 & \dn{0.69} & 0.84 & \dn{0.72} \\
\bottomrule
\end{tabular}
\end{adjustbox}
\caption{Accuracy of picking the user's real text against a topic-matched (Topic) or style-matched (Style) distractor; 200 pairs per task, contr.\ = contrast against five other users. Red: significantly lower than the topic-matched distractor (95\% paired-bootstrap interval).}
\label{tab:graded}
\end{table}

Style-matched distractors lower accuracy for three of the four scorers on at least two tasks (Table~\ref{tab:graded}), most for Style-Embedding on reviews ($0.89 \to 0.68$). Plain LUAR is near ceiling on reviews and topic writing and does not drop. A random distractor is significantly easier than a topic-matched one only for LUAR on abstracts ($0.82$ vs $0.71$) and contrastive LUAR on topic writing ($0.99$ vs $0.96$), so topic matching alone rarely makes pairs harder. When a model scores the distractors it chose itself, accuracy falls to 0.04--0.29 for Style-Embedding and 0.20--0.74 for LUAR: for most users, some other real user's text looks more like the user to the model than the user's own text. The three LLM judges of \S\ref{sec:judges} (style-only prompt) do not find style-matched distractors harder: accuracy drops significantly only on topic writing (Granite $0.83 \to 0.73$ and $0.75$, Llama $0.74 \to 0.62$ for the LUAR-chosen distractor) and not at all for Qwen2.5-7B. Instead, judges gain most from a random distractor (reviews 0.80--0.85 against 0.68--0.70 for the topic-matched one), so they rely on topic, whereas the hard cases of the authorship models are style-matched. We will release the pairs with both levels.

\section{Prompts}
\label{app:prompts}

Placeholders in braces are filled per task: \texttt{\{noun\}} is ``paper abstract'', ``product review'' or ``Reddit post''. The neighbor variants add a block of other users' reviews of the same product and will be released with the code.

\paragraph{Writer (retrieval draft).}
{\scriptsize
\begin{verbatim}
Given a target user's past writing samples and a
new request, your task is to write the {noun} that
this user would write.
Below are past samples written by the target user:
#User Profile:
SAMPLE 1:
{profile entry}

#Request:
{request}

Now, write the {noun} the target user would write
for this request, without any additional
explanation, adhering to the following
instructions.
- Analyze the target user's previous samples to
capture their writing style, tone, vocabulary and
content preferences.
- Address everything the request asks for.
- Write it the way this user would, consistent
with their past writing habits.
Use the format: '{label}:'.
\end{verbatim}
}

\paragraph{Critic.}
{\scriptsize
\begin{verbatim}
You are a Personalization Critic Module. You will
analyze a {noun} written for a target user. Your
task is to evaluate how well the *Generated
Output* is personalized for the Target User and to
give feedback along the specified criteria.
# Your Inputs
Request - what the user asked to be written.
Generated Output - the {noun} to be evaluated.
User Profile - past texts written by the target
user.
# Feedback Criteria
- Tone Consistency: Does the tone and sentiment in
the **Generated Output** align with the user's
writing style?
- Vocabulary Match: Does the vocabulary level in
the **Generated Output** align with that of the
user?
- Sentence Structure: Are the sentence lengths,
complexity, and syntactic structures in the
**Generated Output** similar to those used by the
user?
- Topic Relevance: Is the output content relevant
to the request, free of off-topic information, and
inclusive of the aspects this user typically
covers?
# Analysis Strategy
- Analyze the user's writing style from the **User
Profile**. Your feedback for the first three
criteria (Tone Consistency, Vocabulary Match,
Sentence Structure) should solely be on style and
should not include any content-related
suggestions.
- For Topic Relevance, use the request and the
content focus visible in the **User Profile** to
identify off-topic or missing aspects. This
feedback should solely address content.
You can output 'No further improvement needed'
along a criterion if the performance along it is
exceptional.
# Output Format
Return your output in the following JSON format:
{"Tone Consistency": "...", "Vocabulary Match":
"...", "Sentence Structure": "...", "Topic
Relevance": "..."}
## Test Inputs
#Request:
{request}
#Generated Output:
{draft}
#User Profile:
SAMPLE 1:
{profile entry}

Your output should be a valid json object in
```json ``` block without any additional
explanation.
\end{verbatim}
}

\paragraph{Revision.}
{\scriptsize
\begin{verbatim}
Given a target user's past writing samples and a
new request, your task is to write the {noun} that
this user would write.
Below are past samples written by the target user:
#User Profile:
SAMPLE 1:
{profile entry}

#Request:
{request}

Now, write the {noun} the target user would write
for this request, without any additional
explanation, adhering to the following
instructions.
- Analyze the target user's previous samples to
capture their writing style, tone, vocabulary and
content preferences.
- Address everything the request asks for.
- Write it the way this user would, consistent
with their past writing habits.
Use the format: '{label}:'.

Your previously generated {noun} is: {draft}

Your {noun} has room for improvement. The feedback
on it from an expert is: {feedback}

Based on the improvements suggested in the
feedback, please improve your {noun}, without any
additional explanation. Use the format:
'{label}:'.
\end{verbatim}
}

\paragraph{Knockout.}
{\scriptsize
\begin{verbatim}
You are an impartial evaluator of style and
content alignment. You will be evaluating a {noun}
written by an author. Below are samples of the
author's writing, the input request, and two
candidate texts.
# Author's Writing:
SAMPLE 1:
{profile entry}

# Request:
{request}
# Text A:
{text A}
# Text B:
{text B}
Analyze the samples given under *Author's Writing*
to identify the author's writing style and content
focus. Determine which of the two texts is more
likely to have been written by the author.
Consider each text's similarity with regards to
(1) tone (2) vocabulary level (3) sentence
structure (4) avoidance of off-topic information
(5) inclusion of information relevant to the
request.
# Output Format:
Return the winning option with a brief
explanation, as a valid json object in ```json ```
block:
{"answer": "<A or B>", "explanation": "..."}
\end{verbatim}
}

\paragraph{Judge, reference score.}
{\scriptsize
\begin{verbatim}
You are a helpful assistant. Please act as an
impartial judge and evaluate the quality of the
response to the instruction of the user displayed
below. Based on the scoring criteria, please
provide a score to the response compared to the
reference. Be as objective as possible. You should
consider both content and writing style similarity
to assign a score.

# Your inputs:
-instruction: the instruction provided to the AI
assistant.
-reference: the correct answer to the instruction.
-response: the response generated by the AI
assistant.

# Scoring Criteria:
-Score 0: The answer is completely unrelated to
the reference.
-Score 1: The answer has minor relevance but does
not align with the reference.
-Score 2: The answer has moderate relevance but
contains inaccuracies.
-Score 3: The answer aligns with the reference but
has minor omissions.
-Score 4: The answer is completely accurate and
aligns perfectly with the reference.

# instruction:
{request}

# reference:
{reference}

# response:
{response}

# Output:
Reply with only the score, a single digit from 0
to 4, and nothing else.
\end{verbatim}
}

\paragraph{Judge, profile score (selector).}
{\scriptsize
\begin{verbatim}
You are an impartial evaluator of style and
content alignment of a response text. You will
evaluate a {noun} written by an author. Your task
is to assess how well a given response aligns with
the writing style of a target author and the
content relevance to the input query.

# Your inputs:
- instruction: the input prompt or question
- response: a {noun} to evaluate
- author's writing: past texts written by the same
author

Analyze the samples under the author's writing to
identify the author's writing style. Determine how
likely it is that the given response was written
by the author.

Check for Stylistic Alignment:
- tone (formal, casual, enthusiastic, critical,
etc.)
- vocabulary level and word choice
- sentence structure and phrasing patterns
- level of detail and writing style

Content Relevance:
- addresses the given query
- considers the content preferences of the author
- avoids off-topic or irrelevant information

# Scoring Rubric (0-4)
0 - No alignment: inconsistent in both writing
style and relevance to the query.
1 - Very weak alignment: minimal similarity in
style and/or poor relevance to the query.
2 - Moderate alignment: some stylistic or content
similarity, but clear inconsistencies remain.
3 - Strong alignment: mostly matches the author's
style and is relevant to the query, with minor
issues.
4 - Very high alignment: closely matches the
author's writing style and is highly relevant. It
strongly resembles something the author would
write.

# instruction:
{request}

# author's writing:
{profile}

# response:
{response}

# Output:
Reply with only the score, a single digit from 0
to 4, and nothing else.
\end{verbatim}
}

\section{Full Selection Results}
\label{app:full}

Tables~\ref{tab:full} and~\ref{tab:fulldiv} give every selector against every evaluator.

\begin{table*}[t]
\centering
\scriptsize
\begin{tabular}{@{}llccc@{}}
\toprule
Pool & Selector & Llama reference score & Granite reference score & METEOR \\
\midrule
\multicolumn{5}{@{}l}{\emph{Abstracts}} \\
8 diverse & Random & $-$0.001 [$-$0.006, +0.004] & +0.001 [$-$0.008, +0.011] & \dn{$-$0.44 [$-$0.82, $-$0.06]} \\
8 diverse & Llama & \up{+0.022 [+0.016, +0.029]}$^\ast$ & $-$0.011 [$-$0.027, +0.005] & \up{+1.59 [+0.97, +2.24]} \\
8 diverse & Granite & \up{+0.010 [+0.003, +0.016]} & $-$0.009 [$-$0.025, +0.007]$^\ast$ & \up{+1.55 [+1.04, +2.10]} \\
8 diverse & Both & \up{+0.013 [+0.006, +0.019]} & $-$0.010 [$-$0.026, +0.006] & \up{+1.70 [+1.16, +2.24]} \\
8 diverse & Oracle & \up{+0.044 [+0.038, +0.049]} & \up{+0.040 [+0.027, +0.055]} & \up{+4.37 [+3.87, +4.90]} \\
8 same-prompt & Random & +0.000 [$-$0.004, +0.005] & +0.002 [$-$0.006, +0.011] & $-$0.07 [$-$0.45, +0.33] \\
8 same-prompt & Llama & \up{+0.022 [+0.017, +0.028]}$^\ast$ & $-$0.002 [$-$0.018, +0.013] & \up{+1.52 [+0.99, +2.07]} \\
8 same-prompt & Granite & \up{+0.011 [+0.005, +0.017]} & $-$0.004 [$-$0.018, +0.008]$^\ast$ & \up{+1.13 [+0.62, +1.68]} \\
8 same-prompt & Both & \up{+0.015 [+0.009, +0.021]} & $-$0.004 [$-$0.018, +0.009] & \up{+1.31 [+0.80, +1.88]} \\
8 same-prompt & Oracle & \up{+0.039 [+0.034, +0.044]} & \up{+0.035 [+0.024, +0.048]} & \up{+4.22 [+3.77, +4.69]} \\
6 diverse & Random & $-$0.002 [$-$0.007, +0.003] & +0.000 [$-$0.010, +0.011] & \dn{$-$0.53 [$-$0.92, $-$0.14]} \\
6 diverse & Llama & \up{+0.021 [+0.016, +0.027]}$^\ast$ & $-$0.011 [$-$0.028, +0.005] & \up{+1.64 [+1.04, +2.27]} \\
6 diverse & Granite & \up{+0.011 [+0.005, +0.018]} & $-$0.009 [$-$0.025, +0.005]$^\ast$ & \up{+1.49 [+0.97, +2.03]} \\
6 diverse & Both & \up{+0.015 [+0.009, +0.022]} & $-$0.009 [$-$0.025, +0.005] & \up{+1.64 [+1.09, +2.19]} \\
6 diverse & Oracle & \up{+0.040 [+0.035, +0.046]} & \up{+0.039 [+0.026, +0.053]} & \up{+3.93 [+3.46, +4.45]} \\
6 same-prompt & Random & +0.000 [$-$0.004, +0.005] & +0.002 [$-$0.006, +0.010] & $-$0.07 [$-$0.44, +0.32] \\
6 same-prompt & Llama & \up{+0.022 [+0.016, +0.027]}$^\ast$ & +0.002 [$-$0.012, +0.016] & \up{+1.28 [+0.73, +1.81]} \\
6 same-prompt & Granite & \up{+0.010 [+0.004, +0.015]} & $-$0.003 [$-$0.016, +0.009]$^\ast$ & \up{+0.98 [+0.45, +1.53]} \\
6 same-prompt & Both & \up{+0.013 [+0.007, +0.018]} & $-$0.001 [$-$0.015, +0.011] & \up{+1.10 [+0.59, +1.64]} \\
6 same-prompt & Oracle & \up{+0.036 [+0.032, +0.041]} & \up{+0.032 [+0.021, +0.044]} & \up{+3.75 [+3.29, +4.22]} \\
\midrule
\multicolumn{5}{@{}l}{\emph{Reviews}} \\
8 diverse & Random & $-$0.010 [$-$0.025, +0.006] & +0.002 [$-$0.015, +0.020] & $-$0.15 [$-$0.67, +0.45] \\
8 diverse & Llama & \up{+0.026 [+0.006, +0.047]}$^\ast$ & \up{+0.032 [+0.010, +0.057]} & \up{+2.12 [+1.29, +3.04]} \\
8 diverse & Granite & +0.011 [$-$0.010, +0.032] & \up{+0.041 [+0.019, +0.065]}$^\ast$ & \up{+1.15 [+0.36, +2.09]} \\
8 diverse & Both & \up{+0.020 [+0.002, +0.039]} & \up{+0.042 [+0.022, +0.064]} & \up{+1.54 [+0.72, +2.51]} \\
8 diverse & Oracle & \up{+0.123 [+0.106, +0.143]} & \up{+0.099 [+0.075, +0.125]} & \up{+5.14 [+4.33, +6.13]} \\
8 same-prompt & Random & +0.000 [$-$0.013, +0.015] & +0.001 [$-$0.015, +0.018] & +0.30 [$-$0.22, +0.86] \\
8 same-prompt & Llama & \up{+0.032 [+0.014, +0.051]}$^\ast$ & +0.020 [$-$0.003, +0.043] & \up{+1.99 [+1.20, +2.96]} \\
8 same-prompt & Granite & +0.017 [$-$0.003, +0.038] & +0.022 [+0.000, +0.045]$^\ast$ & \up{+1.62 [+0.79, +2.56]} \\
8 same-prompt & Both & \up{+0.026 [+0.008, +0.044]} & \up{+0.027 [+0.003, +0.051]} & \up{+1.83 [+1.00, +2.79]} \\
8 same-prompt & Oracle & \up{+0.115 [+0.100, +0.133]} & \up{+0.090 [+0.068, +0.113]} & \up{+4.77 [+4.02, +5.66]} \\
6 diverse & Random & $-$0.010 [$-$0.025, +0.007] & +0.004 [$-$0.013, +0.022] & $-$0.23 [$-$0.79, +0.37] \\
6 diverse & Llama & \up{+0.022 [+0.002, +0.044]}$^\ast$ & \up{+0.026 [+0.003, +0.049]} & \up{+1.96 [+1.12, +2.89]} \\
6 diverse & Granite & +0.008 [$-$0.012, +0.029] & \up{+0.040 [+0.018, +0.064]}$^\ast$ & \up{+1.23 [+0.41, +2.16]} \\
6 diverse & Both & +0.016 [$-$0.003, +0.037] & \up{+0.039 [+0.019, +0.061]} & \up{+1.56 [+0.73, +2.52]} \\
6 diverse & Oracle & \up{+0.112 [+0.094, +0.132]} & \up{+0.093 [+0.071, +0.118]} & \up{+4.64 [+3.86, +5.58]} \\
6 same-prompt & Random & $-$0.005 [$-$0.018, +0.009] & $-$0.002 [$-$0.017, +0.015] & +0.27 [$-$0.21, +0.77] \\
6 same-prompt & Llama & \up{+0.021 [+0.003, +0.040]}$^\ast$ & +0.018 [$-$0.003, +0.039] & \up{+1.95 [+1.14, +2.91]} \\
6 same-prompt & Granite & +0.016 [$-$0.004, +0.037] & \up{+0.026 [+0.005, +0.049]}$^\ast$ & \up{+1.56 [+0.71, +2.54]} \\
6 same-prompt & Both & +0.016 [$-$0.004, +0.035] & \up{+0.023 [+0.002, +0.048]} & \up{+1.86 [+1.01, +2.85]} \\
6 same-prompt & Oracle & \up{+0.103 [+0.089, +0.121]} & \up{+0.084 [+0.063, +0.107]} & \up{+4.29 [+3.53, +5.21]} \\
\midrule
\multicolumn{5}{@{}l}{\emph{Topic}} \\
8 diverse & Random & $-$0.013 [$-$0.029, +0.002] & $-$0.018 [$-$0.041, +0.006] & \dn{$-$1.30 [$-$1.94, $-$0.62]} \\
8 diverse & Llama & +0.022 [$-$0.002, +0.044]$^\ast$ & $-$0.007 [$-$0.045, +0.028] & \up{+1.80 [+1.03, +2.59]} \\
8 diverse & Granite & +0.004 [$-$0.018, +0.025] & $-$0.015 [$-$0.047, +0.016]$^\ast$ & \up{+1.24 [+0.41, +2.17]} \\
8 diverse & Both & +0.004 [$-$0.019, +0.025] & $-$0.012 [$-$0.046, +0.022] & \up{+1.28 [+0.48, +2.16]} \\
8 diverse & Oracle & \up{+0.161 [+0.142, +0.180]} & \up{+0.244 [+0.213, +0.279]} & \up{+5.06 [+4.32, +5.91]} \\
8 same-prompt & Random & +0.000 [$-$0.015, +0.015] & $-$0.012 [$-$0.034, +0.009] & +0.06 [$-$0.52, +0.67] \\
8 same-prompt & Llama & +0.018 [$-$0.006, +0.043]$^\ast$ & $-$0.023 [$-$0.062, +0.014] & \up{+1.86 [+1.03, +2.79]} \\
8 same-prompt & Granite & +0.003 [$-$0.023, +0.028] & $-$0.015 [$-$0.053, +0.022]$^\ast$ & \up{+1.63 [+0.68, +2.67]} \\
8 same-prompt & Both & +0.011 [$-$0.014, +0.035] & $-$0.014 [$-$0.052, +0.021] & \up{+1.81 [+0.91, +2.77]} \\
8 same-prompt & Oracle & \up{+0.158 [+0.138, +0.178]} & \up{+0.233 [+0.201, +0.267]} & \up{+5.01 [+4.19, +5.93]} \\
6 diverse & Random & $-$0.014 [$-$0.031, +0.003] & $-$0.017 [$-$0.041, +0.008] & \dn{$-$1.57 [$-$2.24, $-$0.87]} \\
6 diverse & Llama & +0.021 [$-$0.003, +0.043]$^\ast$ & +0.008 [$-$0.030, +0.043] & \up{+1.32 [+0.57, +2.14]} \\
6 diverse & Granite & +0.003 [$-$0.018, +0.024] & $-$0.009 [$-$0.042, +0.025]$^\ast$ & \up{+0.80 [+0.02, +1.72]} \\
6 diverse & Both & $-$0.003 [$-$0.025, +0.020] & $-$0.006 [$-$0.043, +0.029] & \up{+1.01 [+0.23, +1.83]} \\
6 diverse & Oracle & \up{+0.145 [+0.126, +0.164]} & \up{+0.223 [+0.191, +0.257]} & \up{+4.49 [+3.81, +5.27]} \\
6 same-prompt & Random & $-$0.002 [$-$0.017, +0.011] & $-$0.011 [$-$0.032, +0.010] & +0.11 [$-$0.45, +0.70] \\
6 same-prompt & Llama & +0.013 [$-$0.010, +0.035]$^\ast$ & $-$0.029 [$-$0.063, +0.002] & \up{+1.90 [+1.05, +2.85]} \\
6 same-prompt & Granite & $-$0.011 [$-$0.035, +0.011] & $-$0.031 [$-$0.066, +0.004]$^\ast$ & \up{+1.82 [+0.92, +2.85]} \\
6 same-prompt & Both & $-$0.001 [$-$0.024, +0.020] & $-$0.027 [$-$0.062, +0.007] & \up{+1.73 [+0.86, +2.71]} \\
6 same-prompt & Oracle & \up{+0.138 [+0.120, +0.156]} & \up{+0.203 [+0.174, +0.236]} & \up{+4.61 [+3.79, +5.52]} \\
\bottomrule
\end{tabular}
\caption{Draft selection, full results: gain over the retrieval draft for every candidate pool, selector and evaluator, with 95\% intervals. Green / red: significantly above / below zero (95\% CI). $^\ast$: selector and evaluator are the same model. ``8 diverse'' is the original pool of 8 drafts (6 evidence strategies and 2 same-prompt drafts); ``Both'' sums the two judges' profile scores; ``Oracle'' picks with the reference. Drafts by Falcon3-3B-Instruct; $n=200$ per task.}
\label{tab:full}
\end{table*}

\begin{table*}[t]
\centering
\scriptsize
\begin{tabular}{@{}llccc@{}}
\toprule
Comparison & Selector & Llama reference score & Granite reference score & METEOR \\
\midrule
\multicolumn{5}{@{}l}{\emph{Abstracts}} \\
6 diverse $-$ 6 same & Random & $-$0.002 [$-$0.006, +0.001] & $-$0.002 [$-$0.008, +0.005] & \dn{$-$0.47 [$-$0.76, $-$0.19]} \\
6 diverse $-$ 6 same & Llama & $-$0.000 [$-$0.006, +0.005] & $-$0.014 [$-$0.029, +0.002] & +0.36 [$-$0.23, +0.96] \\
6 diverse $-$ 6 same & Granite & +0.002 [$-$0.004, +0.008] & $-$0.006 [$-$0.021, +0.008] & +0.51 [$-$0.06, +1.04] \\
6 diverse $-$ 6 same & Both & +0.002 [$-$0.004, +0.009] & $-$0.008 [$-$0.023, +0.007] & \up{+0.54 [+0.03, +1.04]} \\
6 diverse $-$ 6 same & Oracle & +0.004 [$-$0.000, +0.008] & \up{+0.007 [+0.001, +0.014]} & +0.18 [$-$0.25, +0.62] \\
8 diverse $-$ 8 same & Random & $-$0.002 [$-$0.004, +0.001] & $-$0.001 [$-$0.006, +0.004] & \dn{$-$0.38 [$-$0.59, $-$0.17]} \\
8 diverse $-$ 8 same & Llama & +0.000 [$-$0.005, +0.006] & $-$0.009 [$-$0.023, +0.004] & +0.07 [$-$0.48, +0.62] \\
8 diverse $-$ 8 same & Granite & $-$0.001 [$-$0.007, +0.005] & $-$0.004 [$-$0.019, +0.010] & +0.42 [$-$0.06, +0.88] \\
8 diverse $-$ 8 same & Both & $-$0.002 [$-$0.008, +0.003] & $-$0.006 [$-$0.020, +0.008] & +0.38 [$-$0.07, +0.82] \\
8 diverse $-$ 8 same & Oracle & \up{+0.004 [+0.001, +0.008]} & +0.005 [$-$0.000, +0.012] & +0.15 [$-$0.20, +0.50] \\
\midrule
\multicolumn{5}{@{}l}{\emph{Reviews}} \\
6 diverse $-$ 6 same & Random & $-$0.005 [$-$0.015, +0.005] & +0.006 [$-$0.006, +0.018] & \dn{$-$0.50 [$-$0.88, $-$0.12]} \\
6 diverse $-$ 6 same & Llama & +0.001 [$-$0.021, +0.024] & +0.008 [$-$0.017, +0.034] & +0.01 [$-$0.57, +0.57] \\
6 diverse $-$ 6 same & Granite & $-$0.009 [$-$0.029, +0.012] & +0.014 [$-$0.010, +0.037] & $-$0.33 [$-$0.92, +0.26] \\
6 diverse $-$ 6 same & Both & +0.001 [$-$0.017, +0.020] & +0.016 [$-$0.006, +0.037] & $-$0.30 [$-$0.92, +0.29] \\
6 diverse $-$ 6 same & Oracle & +0.008 [$-$0.002, +0.019] & +0.009 [$-$0.002, +0.021] & +0.35 [$-$0.19, +0.93] \\
8 diverse $-$ 8 same & Random & \dn{$-$0.010 [$-$0.018, $-$0.002]} & +0.001 [$-$0.007, +0.011] & \dn{$-$0.45 [$-$0.77, $-$0.14]} \\
8 diverse $-$ 8 same & Llama & $-$0.006 [$-$0.025, +0.014] & +0.012 [$-$0.011, +0.037] & +0.13 [$-$0.39, +0.66] \\
8 diverse $-$ 8 same & Granite & $-$0.007 [$-$0.026, +0.013] & +0.019 [$-$0.009, +0.046] & $-$0.47 [$-$1.00, +0.08] \\
8 diverse $-$ 8 same & Both & $-$0.006 [$-$0.024, +0.012] & +0.015 [$-$0.009, +0.040] & $-$0.29 [$-$0.86, +0.29] \\
8 diverse $-$ 8 same & Oracle & +0.008 [$-$0.000, +0.017] & +0.009 [$-$0.000, +0.021] & +0.38 [$-$0.10, +0.94] \\
\midrule
\multicolumn{5}{@{}l}{\emph{Topic}} \\
6 diverse $-$ 6 same & Random & $-$0.012 [$-$0.023, +0.000] & $-$0.007 [$-$0.024, +0.011] & \dn{$-$1.68 [$-$2.38, $-$1.06]} \\
6 diverse $-$ 6 same & Llama & +0.008 [$-$0.015, +0.031] & \up{+0.037 [+0.002, +0.071]} & $-$0.58 [$-$1.49, +0.22] \\
6 diverse $-$ 6 same & Granite & +0.014 [$-$0.008, +0.036] & +0.022 [$-$0.014, +0.057] & \dn{$-$1.02 [$-$1.81, $-$0.29]} \\
6 diverse $-$ 6 same & Both & $-$0.001 [$-$0.023, +0.022] & +0.020 [$-$0.013, +0.056] & $-$0.72 [$-$1.52, +0.04] \\
6 diverse $-$ 6 same & Oracle & +0.007 [$-$0.007, +0.022] & +0.020 [$-$0.009, +0.048] & $-$0.12 [$-$0.81, +0.51] \\
8 diverse $-$ 8 same & Random & \dn{$-$0.014 [$-$0.023, $-$0.004]} & $-$0.006 [$-$0.019, +0.006] & \dn{$-$1.36 [$-$1.83, $-$0.91]} \\
8 diverse $-$ 8 same & Llama & +0.003 [$-$0.020, +0.026] & +0.015 [$-$0.019, +0.047] & $-$0.06 [$-$0.78, +0.62] \\
8 diverse $-$ 8 same & Granite & +0.001 [$-$0.021, +0.022] & +0.000 [$-$0.030, +0.032] & $-$0.38 [$-$1.15, +0.27] \\
8 diverse $-$ 8 same & Both & $-$0.008 [$-$0.027, +0.014] & +0.002 [$-$0.028, +0.033] & $-$0.53 [$-$1.30, +0.20] \\
8 diverse $-$ 8 same & Oracle & +0.003 [$-$0.008, +0.014] & +0.011 [$-$0.014, +0.038] & +0.05 [$-$0.56, +0.59] \\
\bottomrule
\end{tabular}
\caption{Diverse versus same-prompt pools, full results: diverse pool minus same-prompt pool of equal size, per selector and evaluator. Positive values favor diverse candidates.}
\label{tab:fulldiv}
\end{table*}

\end{document}